\documentclass{article}

\PassOptionsToPackage{numbers,sort&compress}{natbib}
\usepackage{style,times}
\setcitestyle{numbers,square,comma}

\usepackage{amsmath,amssymb}
\usepackage{booktabs,colortbl,longtable,multirow}
\usepackage{enumitem,graphicx}
\usepackage{algorithm,algorithmic}

\definecolor{citeBlue}{HTML}{4A90E2}
\definecolor{speedBlue}{HTML}{2B7DE9}
\definecolor{algComment}{HTML}{2E6DA4}
\definecolor{refRed}{HTML}{C4352B}
\definecolor{refGreen}{HTML}{1E7E3E}

\makeatletter
\def\LT@makecaption#1#2#3{%
  \LT@mcol\LT@cols c{\hbox to\z@{\hss\parbox[t]\LTcapwidth{%
    \reset@font\normalsize
    \sbox\@tempboxa{#1{{\preprintheadingfont\bfseries #2:} }#3}%
    \ifdim\wd\@tempboxa>\hsize
      #1{{\preprintheadingfont\bfseries #2:} }#3%
    \else
      \hbox to\hsize{\hfil\box\@tempboxa\hfil}%
    \fi
    \endgraf\vskip\baselineskip}%
  \hss}}}
\makeatother

\newcommand{\AlgSection}[1]{\item[]\rule{0pt}{11pt}\textcolor{algComment}{\textit{\# #1}}}

\newcommand{\method}{\textsc{RetroInferV2}}

\usepackage[colorlinks=true,citecolor=citeBlue,linkcolor=black,urlcolor=citeBlue]{hyperref}
\hypersetup{
  pdftitle={RetroInferV2: A Faster and More Accurate Sparse Attention Engine via Second-Order Estimation and GPU-Centric Fused Execution},
  pdfauthor={Yaoqi Chen, Baotong Lu, Qianxi Zhang, Qi Chen},
  pdfsubject={Technical Report}
}
\ExplSyntaxOn
\AddToHook{begindocument/end}{
  \NewCommandCopy{\origref}{\ref}
  \RenewDocumentCommand{\ref}{s m}{
    \group_begin:
      \str_set:Nn \l_tmpa_str {#2}
      \bool_if:nTF
        {
          \str_if_eq_p:ee { \str_range:Nnn \l_tmpa_str {1}{4} } {fig:} ||
          \str_if_eq_p:ee { \str_range:Nnn \l_tmpa_str {1}{4} } {tab:} ||
          \str_if_eq_p:ee { \str_range:Nnn \l_tmpa_str {1}{4} } {alg:}
        }
        { \hypersetup{linkcolor=refRed} }
        {
          \bool_if:nT
            {
              \str_if_eq_p:ee { \str_range:Nnn \l_tmpa_str {1}{4} } {sec:} ||
              \str_if_eq_p:ee { \str_range:Nnn \l_tmpa_str {1}{7} } {subsec:} ||
              \str_if_eq_p:ee { \str_range:Nnn \l_tmpa_str {1}{4} } {app:}
            }
            { \hypersetup{linkcolor=refGreen} }
        }
      \IfBooleanTF{#1}{\origref*{#2}}{\origref{#2}}
    \group_end:
  }
}
\ExplSyntaxOff

\title{\fontsize{13.5}{17.5}\selectfont
  RetroInferV2: A Faster and More Accurate Sparse Attention Engine\\
  via Second-Order Estimation and GPU-Centric Fused Execution}
\author{%
  \textbf{Yaoqi Chen$^{1,2}$, Baotong Lu$^{1}$, Qianxi Zhang$^{1}$, Qi Chen$^{1}$} \\[5pt]
  $^{1}$Microsoft \quad $^{2}$University of Science and Technology of China \\[4pt]
  {\small\texttt{yaoqi\_chen@mail.ustc.edu.cn} \quad \texttt{baotonglu@microsoft.com}}%
}

\begin{document}
\maketitle

\begin{abstract}
Long-context LLM inference is increasingly bottlenecked by key--value (KV) cache capacity and memory bandwidth, making sparse attention a promising approach for scalable execution. 
RetroInfer addresses this challenge with a training-free, cluster-based sparse attention engine designed to maximize decoding throughput. It retrieves important KVs by vector search and estimates attention scores for the remaining clusters using their centroids to handle dynamic sparsity. Meanwhile, it offloads the KV cache to CPU memory to reduce GPU memory pressure and employs CPU-managed LRU caching to minimize PCIe traffic. Its effectiveness relies on accurate attention estimation and careful system-level optimization.
Building on it, we present \method{}, which further improves accuracy and efficiency through algorithmic and systematic innovations. First, we introduce \textit{second-order estimation}, which analyzes the residual errors of the original first-order estimation through Taylor expansion and applies a second-order correction using diagonal cluster variance, without fetching additional tokens. On the system side, we introduce \textit{GPU-centric fused execution}, featuring a parallel GPU-side CLOCK kernel that accelerates cache management by up to 7.3$\times$ and enables full-path CUDA Graph capture, as well as a fused sparse attention kernel that reduces redundant HBM access and cuts attention latency by up to 81.7\%. Experiments show that \method{} narrows the accuracy gap to full attention by over 30\% on RULER and 80\% on LongBench, while delivering up to 67\% higher peak throughput than the original RetroInfer. The code is available at \url{https://github.com/microsoft/RetrievalAttention}.
\end{abstract}

\section{Introduction}
\label{sec:intro}

Long-context processing has become an essential requirement for modern large language models (LLMs). Codebase-level editing~\citep{jimenez2024swebench}, multi-document analysis~\citep{longbenchv2}, multi-turn agents~\citep{wang2025openhands}, and long-horizon reasoning~\citep{deepseekr1} can easily scale to millions of tokens. During decoding, however, each generated token must attend over the full past key--value (KV) cache. Since the KV cache grows linearly with sequence length and batch size, it quickly exhausts GPU memory capacity and saturates memory bandwidth when scanned at every decoding step~\citep{kwon2023efficient}. To address this, \emph{sparse attention}~\citep{streamingllm,quest,lee2024InfiniGen,magicpig,zhang2024pqcache,retrievalattention,retroinfer} exploits the inherent sparsity of softmax attention to read only a small subset of query-relevant tokens, substantially reducing memory traffic and offering a promising direction for efficient long-context LLM inference.

RetroInfer~\citep{retroinfer} is a cluster-based sparse attention engine that leverages vector search to identify critical tokens and maximize decoding throughput. It introduces an attention-aware vector index (\emph{Wave Index}) to organize and retrieve KVs and estimate the remaining attention scores via cluster centroids, adapting to dynamic sparsity. It also offloads the KV cache to CPU memory to alleviate GPU memory pressure and employs a heterogeneous GPU--CPU \emph{Wave Buffer} with CPU-managed LRU caching to minimize PCIe traffic. 

While recent trainable sparse attention methods~\citep{yuan2025native, deepseekv32, deepseekv4, lu2025moba, gao2024seerattention, wei2026hysparse2, lai2026msa} improve sparse attention quality and reduce KV footprint through native training, compression, and cross-layer KV sharing, training-free engines like RetroInfer remain valuable and complementary. First, without requiring any retraining or architectural changes, RetroInfer accelerates existing dense checkpoints and domain-specific fine-tuned models. Second, whereas trainable sparse methods still assume GPU-resident KV caches and hit capacity walls at extreme lengths or large batches, RetroInfer's CPU offloading further frees GPU memory for higher concurrency.

RetroInfer (hereafter \textbf{V1}) preserves full-attention-level accuracy while delivering up to $4.4\times$ higher decoding throughput than full attention. However, further analysis reveals three limitations in its design and implementation.
\textbf{First}, V1's first-order estimation provides only a lower bound and ignores within-cluster key dispersion. As our Taylor analysis~\citep{taylor1715methodus} reveals, this causes V1 to systematically underestimate the attention mass of high-variance clusters, thereby compromising estimation accuracy.
\textbf{Second}, placing LRU cache control logic on the CPU forces each layer to transfer cluster IDs and block indices between CPU and GPU and wait for CPU threads to resolve hits and misses. Although V1 mitigates part of this cost with asynchronous cache updates, these host round-trips incur substantial overhead at relatively light workloads and prevent full-path CUDA Graph~\citep{cudagraph} capture.
\textbf{Third}, V1 gathers scattered KV blocks (steady tokens, GPU cache hits, and host misses) into a contiguous execution buffer before attention, adding an extra round of HBM reads and writes to memory-bound decoding. At large batch sizes or very long contexts, this redundant HBM traffic can cost as much as attention computation itself.

Based on these analyses, we propose \method{} (hereafter \textbf{V2}), which redesigns the estimation and execution pipeline through \emph{second-order estimation} and \emph{GPU-centric fused execution}. On the algorithmic side (\S\ref{subsec:second-order}), our second-order Taylor analysis shows that the residual error of the first-order estimation depends on the within-cluster key covariance matrix. To avoid the prohibitive cost of full covariance matrices, V2 simplifies it to a diagonal matrix, storing only one additional $d$-dimensional variance vector per cluster in the \emph{Meta Index} to correct the first-order estimate. Empirical analyses confirm that this lightweight correction effectively improves estimation accuracy with minimal overhead. 

On the system side, V2 moves cache control logic and mapping tables onto the GPU (\S\ref{subsec:gpu-clock}). To avoid the pointer chasing and lock contention of doubly-linked LRU lists on SIMT hardware, it adopts a GPU-friendly CLOCK replacement policy~\citep{corbato} implemented as a single CUDA kernel. Leveraging lightweight hardware atomics for lock-free hit tracking, fine-grained eviction, and block allocation, it processes retrieved clusters in parallel while enabling full-path CUDA Graph capture. Furthermore, V2 fuses V1's gather copy and attention computation into a unified kernel (\S\ref{subsec:fused-attn}). Instead of copying to an intermediate execution buffer, the fused kernel streams steady-zone tokens, GPU-cached blocks, host-mapped miss blocks, and estimation metadata directly into shared memory to compute attention tile by tile, eliminating redundant HBM reads and writes.

Extensive evaluation of \method{} demonstrates consistent improvements in both accuracy and efficiency. Under the same retrieval and estimation budget, second-order estimation reduces the average accuracy gap to full attention by $31.8\%$ on RULER~\citep{ruler} and $80.6\%$ on LongBench~\citep{longbench}, with up to $14.3\%$ relative gains on low-sparsity tasks. The GPU-side CLOCK kernel speeds up cache management by up to $7.3\times$ with nearly identical cache miss ratios, while the fused sparse attention kernel reduces attention latency by up to $81.7\%$. Combined, these optimizations reduce decoding latency (TPOT) by up to $51.7\%$ over V1, delivering $30\%\text{--}67\%$ higher peak decoding throughput than V1, and up to $6.4\times$ over full attention.

\section{A Brief Review of RetroInfer}
\label{sec:preliminaries}

\begin{figure}[!htb]
  \centering
  \includegraphics[width=\linewidth]{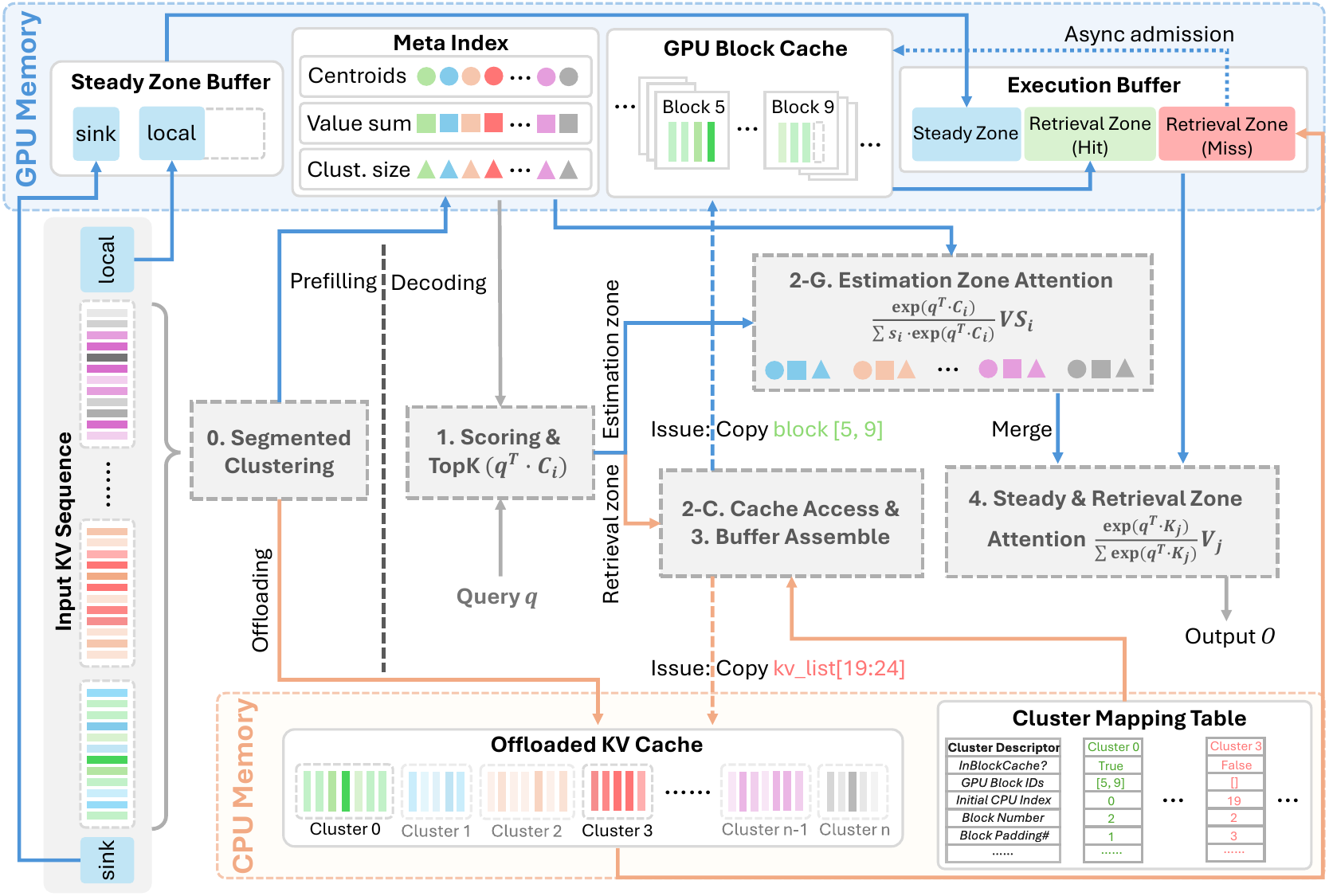}
  \caption{Overview of RetroInfer~\citep{retroinfer}. During prefill, sink and local-window KVs remain in the GPU \emph{Steady Zone Buffer}, while the remaining KVs undergo segmented clustering (Step~0), which builds the GPU-resident \emph{Meta Index} to store cluster metadata and offloads full KVs to CPU memory ordered by cluster. During decoding, it first computes attention scores between the query and centroids to separate retrieval and estimation zones (Step~1); the GPU then computes estimation-zone attention (Step~2-G) while the CPU reads the \emph{Cluster Mapping Table} to resolve cache hits and misses (Step~2-C) and launches a CUDA kernel to assemble steady, hit, and miss blocks into a contiguous \emph{Execution Buffer} (Step~3) before final attention and merging (Step~4).}
  \label{fig:v1-overview}
\end{figure}

We first outline the architecture and key components of RetroInfer~\citep{retroinfer} before diving into the details of \method{}. As illustrated in Figure~\ref{fig:v1-overview}, RetroInfer contains two core components: an attention-aware vector index (\emph{Wave Index}) and a heterogeneous GPU--CPU memory manager (\emph{Wave Buffer}). We briefly review each component below.

\subsection{Wave Index and Attention Estimation}
Wave Index is constructed during prefilling via \emph{segmented clustering}. It partitions post-RoPE keys into 8K-token segments and independently applies spherical $k$-means~\citep{hornik2012spherical} to each segment in parallel on GPU. This approach keeps index construction lightweight while maintaining high clustering quality. To reduce GPU memory usage, full KV vectors are stored in CPU DRAM in cluster-organized form, while a compact \emph{Meta Index} resides in GPU memory. For each cluster $i$ containing $s_i$ tokens, the Meta Index stores its key centroid $\mathbf{C}_i = \frac{1}{s_i}\sum_{j=1}^{s_i}\mathbf{k}_j$, value sum $\mathbf{VS}_i = \sum_{j=1}^{s_i}\mathbf{V}_j$, and size $s_i$.

At each decoding step, each query head $\mathbf{q}_h$ computes scaled dot products with the centroids $\mathbf{C}_i$ of its associated KV head, yielding centroid logits $\bar{x}_{h,i} = \mathbf{q}_h \cdot \mathbf{C}_i^T / \sqrt{d}$. We apply softmax over the centroids for each query head, then aggregate the resulting probabilities across query heads sharing the same KV head to obtain each cluster's score. Based on this ranking, RetroInfer partitions the context into three zones:
\begin{enumerate}[leftmargin=*]
  \item \textbf{Steady zone}: following prior findings~\citep{streamingllm} that initial tokens (attention sinks) and the recent local window are consistently important, RetroInfer keeps them in the GPU \emph{Steady Zone Buffer} and always includes them in attention computation.
  \item \textbf{Retrieval zone}: the top-$r$ clusters selected by the aggregated centroid scores, whose member KV tokens are loaded for exact attention. Let $T$ denote the combined set of exact tokens from the steady and retrieval zones.
  \item \textbf{Estimation zone}: the next $m - r$ clusters (denoted $E$), whose attention contribution is estimated directly from the Meta Index without accessing full KV vectors. This zone accommodates dynamic sparsity and improves sparse attention accuracy.
\end{enumerate}
Let $x_{h,t} = \mathbf{q}_h \cdot \mathbf{k}_t^T / \sqrt{d}$ denote the exact score for token $t \in T$. RetroInfer approximates the attention score of every key in an estimated cluster $i \in E$ using its centroid $\mathbf{C}_i$, yielding the overall attention output:
\begin{equation}
  \mathbf{O}_h^{\text{V1}} =
  \frac{\sum_{t \in T} e^{x_{h,t}} \mathbf{V}_t \;+\; \sum_{i \in E} e^{\bar{x}_{h,i}} \mathbf{VS}_i}
       {\sum_{t \in T} e^{x_{h,t}} \;+\; \sum_{i \in E} s_i\, e^{\bar{x}_{h,i}}}.
  \label{eq:v1-attn}
\end{equation}
Since $\mathbf{VS}_i$ already sums over $s_i$ tokens, $s_i$ weights only the denominator term $s_i e^{\bar{x}_{h,i}}$ without multiplying $\mathbf{VS}_i$ again. This centroid-based formulation acts as a first-order approximation that provably provides a lower bound on the sum of exact attention scores within each cluster by Jensen's inequality~\citep{jensen1906fonctions}.

\subsection{Wave Buffer and Execution Flow}
RetroInfer introduces Wave Buffer to reduce data-movement overhead in heterogeneous CPU--GPU execution. To alleviate PCIe bandwidth pressure when fetching retrieved KV clusters, Wave Buffer maintains a \emph{GPU Block Cache} that retains frequently accessed KV blocks, exploiting strong temporal locality across consecutive decoding steps (typically $79\text{--}97\%$ cluster overlap). A CPU-side LRU controller manages this cache, using a \emph{Cluster Mapping Table} to map logical cluster IDs to physical GPU or CPU block indices and maintaining a doubly linked LRU list. Cache updates are decoupled from lookups and executed asynchronously, allowing CPU-side cache management to overlap with GPU attention computation and partially hide its overhead.

After cache lookup, RetroInfer assembles the required tokens into a contiguous GPU \emph{Execution Buffer}, gathering steady tokens from the Steady Zone Buffer, cache hits from the GPU Block Cache, and cache misses from the CPU-resident KV cache over PCIe. This staging is necessary because standard FlashAttention~\citep{flash2} does not support fine-grained sparse block layouts. In particular, variable-sized clusters mapped to fixed-size blocks produce partially filled tail blocks (internal fragmentation), which standard kernels cannot mask at the block level. RetroInfer therefore runs FlashAttention over the contiguous Execution Buffer. However, this staging incurs an extra round of HBM reads and writes, whose latency can even exceed that of attention computation itself when context or batch grows.

\section{\method{} Design}
\label{sec:design}

\begin{figure}[!htb]
  \centering
  \includegraphics[width=\linewidth]{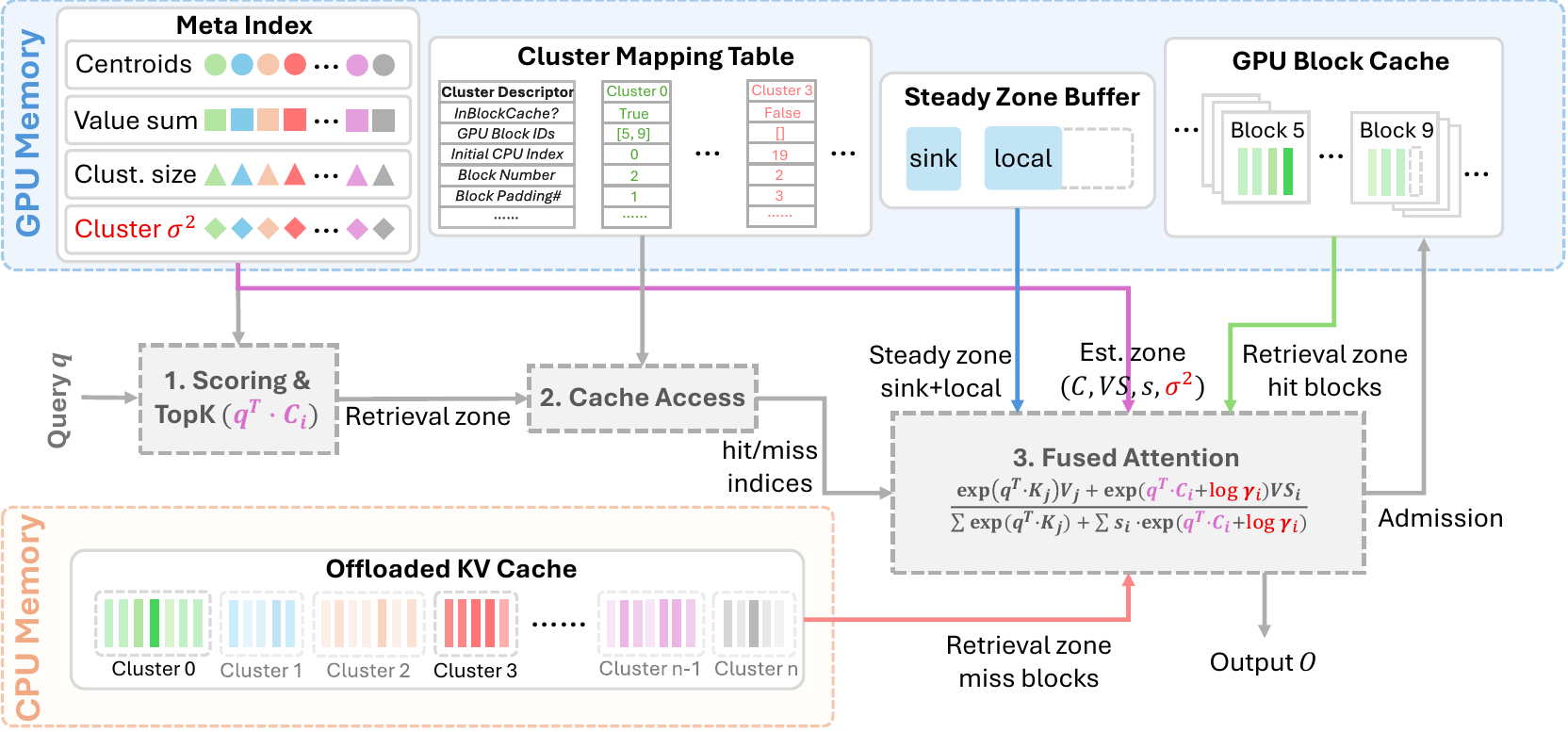}
  \caption{Decoding workflow of \method{}. The prefill stage is omitted as it remains largely identical to V1. Compared with V1, V2 extends the GPU-resident \emph{Meta Index} with diagonal key variance ($\boldsymbol{\sigma}^2$), moves the \emph{Cluster Mapping Table} and cache control into GPU, and eliminates the intermediate \emph{Execution Buffer}. After TopK selection (Step~1), an on-GPU CLOCK kernel resolves cache hits and misses for the retrieval zone in parallel to produce \texttt{hit/miss} indices (Step~2). A single fused sparse attention kernel then directly streams steady tokens, variance-corrected estimation metadata, GPU cache hits, and CPU miss blocks to compute the final output $\mathbf{O}$ while admitting missed blocks into the \emph{GPU Block Cache} (Step~3).}
  \label{fig:v2-arch}
\end{figure}

\method{} retains V1's cluster-based Wave Index, tripartite zone partitions and CPU-GPU memory layouts, but redesigns the post-selection pipeline as illustrated in Figure~\ref{fig:v2-arch}. Algorithmically, it extends the Meta Index with key variance $\boldsymbol{\sigma}^2$ for each cluster to correct first-order estimation errors (\S\ref{subsec:second-order}). Systematically, it moves cache control logic to the GPU via a parallel CLOCK kernel (\S\ref{subsec:gpu-clock}) and replaces V1's gather-then-attention with a fused sparse attention kernel to reduce redundant HBM access (\S\ref{subsec:fused-attn}).

\subsection{Second-Order Attention Estimation}
\label{subsec:second-order}

Jensen's inequality~\citep{jensen1906fonctions} guarantees that V1's centroid-based estimation provides a lower bound on the sum of attention scores for each cluster:
\begin{equation}
  s \cdot e^{\mathbf{q}\cdot \mathbf{C}^T / \sqrt{d}} \le \sum_{i=1}^{s} e^{\mathbf{q}\cdot \mathbf{k}_i^T / \sqrt{d}}.
  \label{eq:lower_bound}
\end{equation}
To understand the gap between this first-order estimate and the true sum, we perform a second-order Taylor expansion~\citep{taylor1715methodus} on the exponential attention scores. Consider a cluster with $s$ key vectors $\{\mathbf{k}_1, \mathbf{k}_2, \dots, \mathbf{k}_s\}$ and centroid $\mathbf{C} = \frac{1}{s}\sum_{i=1}^{s} \mathbf{k}_i$. Let $x_i = \mathbf{q}\cdot \mathbf{k}_i^T / \sqrt{d}$ and $\bar{x} = \mathbf{q}\cdot \mathbf{C}^T / \sqrt{d}$. By linearity, $\bar{x} = \frac{1}{s}\sum_{i=1}^{s} x_i$. Defining the within-cluster key covariance matrix as $\mathbf{\Sigma} = \frac{1}{s}\sum_{i=1}^{s}(\mathbf{k}_i - \mathbf{C})(\mathbf{k}_i - \mathbf{C})^T$, the variance of the inner-product scores $x_i$ can be written as:
\begin{equation}
  \operatorname{Var}(x)
  = \frac{1}{s}\sum_{i=1}^{s}(x_i - \bar{x})^2
  = \frac{1}{s}\sum_{i=1}^{s}\left(\frac{\mathbf{q}\cdot (\mathbf{k}_i - \mathbf{C})^T}{\sqrt{d}}\right)^2
  = \frac{\mathbf{q}\mathbf{\Sigma}\mathbf{q}^T}{d}.
  \label{eq:var_x}
\end{equation}
We then define the estimation error as $\epsilon = \sum_{i=1}^{s} e^{x_i} - s \cdot e^{\bar{x}}$. Since $k$-means clustering keeps $x_i$ close to $\bar{x}$, we approximate $e^{x_i}$ with a second-order Taylor expansion around $\bar{x}$. Letting $\delta_i = x_i - \bar{x}$, we obtain:
\begin{equation}
  \begin{aligned}
    \epsilon &\approx \sum_{i=1}^{s}\left(e^{\bar{x}} + e^{\bar{x}}\delta_i + \frac{e^{\bar{x}}}{2}\delta_i^2\right) - s \cdot e^{\bar{x}} \\
             &= e^{\bar{x}}\sum_{i=1}^{s}\delta_i + \frac{e^{\bar{x}}}{2}\sum_{i=1}^{s}\delta_i^2 \\
             &= \frac{s \cdot e^{\bar{x}}}{2}\cdot \operatorname{Var}(x),
  \end{aligned}
  \label{eq:error_taylor}
\end{equation}
where the first-order term vanishes since $\sum_{i=1}^{s}\delta_i = 0$ by definition of the centroid. Substituting Eq.~\eqref{eq:var_x} yields:
\begin{equation}
  \epsilon \approx \frac{1}{2d} \cdot s \cdot e^{\mathbf{q}\cdot \mathbf{C}^T / \sqrt{d}} \cdot \mathbf{q}\mathbf{\Sigma}\mathbf{q}^T.
  \label{eq:taylor}
\end{equation}

\begin{figure}[!htb]
  \centering
  \begin{minipage}[b]{0.49\linewidth}
    \centering
    \includegraphics[width=\linewidth]{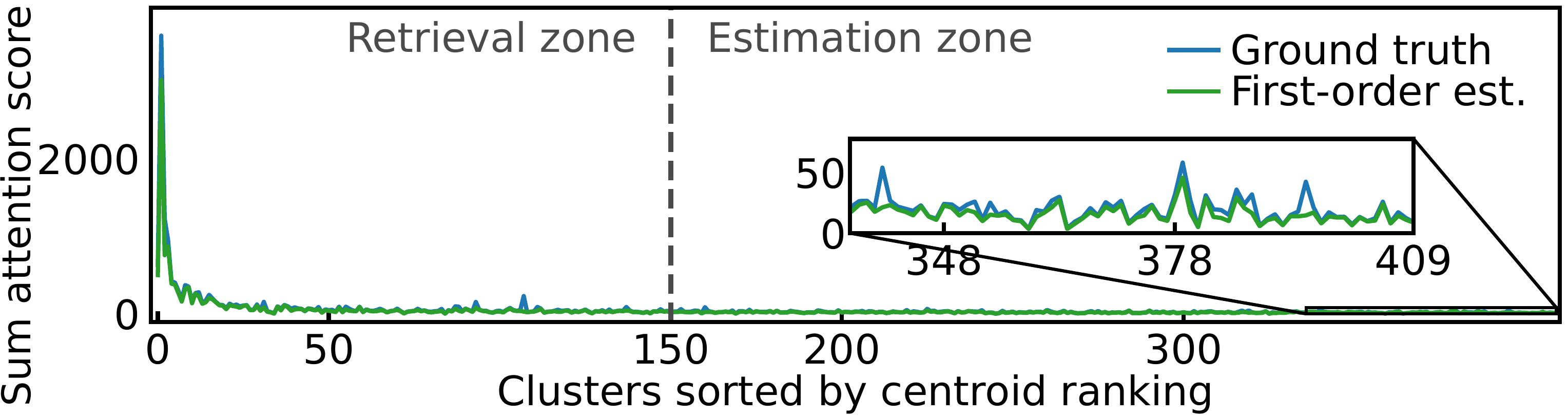}\\[2pt]
    {\small (a) Layer 0, Head 8}
  \end{minipage}\hfill
  \begin{minipage}[b]{0.49\linewidth}
    \centering
    \includegraphics[width=\linewidth]{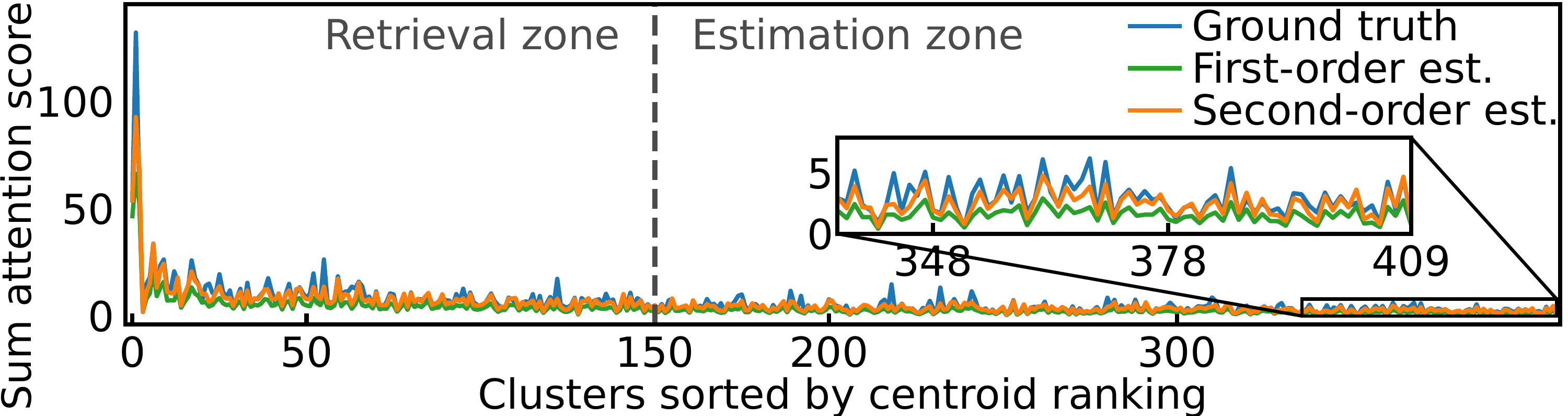}\\[2pt]
    {\small (b) Layer 0, Head 30}
  \end{minipage}
  \caption{Sum of attention scores for clusters sorted by centroids in Llama 3.1-8B on the RULER \texttt{fwe} task at $128\text{K}$ context (curves are non-monotonic due to varying cluster sizes $s_i$). (a) On Head 8, within-cluster variance is small and V1 closely tracks the exact value. (b) On Head 30, larger variance creates a clear gap under first-order estimation (green line), which V2's second-order correction (orange line) narrows.}
  \label{fig:mass}
\end{figure}

Equation~\eqref{eq:taylor} shows that the residual error is jointly influenced by two factors: (1) the estimated score $s \cdot e^{\mathbf{q}\cdot \mathbf{C}^T / \sqrt{d}}$, and (2) the cluster variance along the query direction $\mathbf{q}\mathbf{\Sigma}\mathbf{q}^T$. In many heads, first-order estimation already tracks the ground truth closely (Figure~\ref{fig:mass}a), as $k$-means reduces within-cluster variance and estimation applies to non-retrieved clusters with lower centroid scores. However, when these two factors compound, such as on large clusters in denser regions of the key space where the query aligns with high-variance dimensions, first-order estimation exhibits visible underestimation across the estimation zone (Figure~\ref{fig:mass}b).

To mitigate the underestimation of first-order estimation on high-variance clusters, we incorporate Eq.~\eqref{eq:taylor} as a multiplicative correction factor $\gamma$:
\begin{equation}
  \sum_{i=1}^{s} e^{x_i} \approx \gamma \cdot s \cdot e^{\bar{x}},
  \qquad\text{where}\quad
  \gamma = 1 + \frac{\mathbf{q}\mathbf{\Sigma}\mathbf{q}^T}{2d}.
  \label{eq:correction}
\end{equation}
Computing and storing the full $d\times d$ covariance matrix $\mathbf{\Sigma}$ for every cluster is prohibitively expensive. We therefore approximate $\mathbf{\Sigma}$ by its diagonal, storing only one additional $d$-dimensional variance vector $\boldsymbol{\sigma}^2 \in \mathbb{R}^d$ per cluster in the Meta Index:
\begin{equation}
  \sigma_j^2 = \frac{1}{s}\sum_{i=1}^{s}(k_{i,j} - C_j)^2,
  \qquad
  \gamma \approx 1 + \frac{1}{2d}\sum_{j=1}^{d} q_j^2 \cdot \sigma_j^2.
  \label{eq:diag-var}
\end{equation}
We then replace the cluster size and value sum in Eq.~\eqref{eq:v1-attn} with their corrected counterparts to adjust each cluster's contribution:
\begin{equation}
  \tilde{s}_i = s_i \cdot \gamma_i,
  \qquad
  \widetilde{\mathbf{VS}}_i = \mathbf{VS}_i \cdot \gamma_i.
  \label{eq:corrected-terms}
\end{equation}

In practice, since different query heads attend along different directions of the key space, V2 computes the correction factor independently for each query head $\mathbf{q}_h$ and estimated cluster $i$:
\begin{equation}
  \gamma_{h,i} = 1 + \frac{1}{2d}\sum_{j=1}^{d} q_{h,j}^2 \cdot \sigma_{i,j}^2.
  \label{eq:per-head}
\end{equation}
In our implementation, we introduce three optimizations to reduce runtime overhead while preserving numerical accuracy. First, the constant factor $1/(2d)$ is folded into the stored variance vector ($\boldsymbol{\sigma}_i^2 / (2d)$) during segmented clustering, avoiding redundant scaling at decode time. Second, under Grouped-Query Attention (GQA,~\citep{ainslie2023gqa}), query heads sharing the same KV head execute together within a single thread block, allowing each cluster's variance vector to be loaded once into shared memory and reused across all query heads in the group to compute their respective $\gamma_{h,i}$. Third, rather than scaling $\mathbf{VS}_i$ to materialize $\widetilde{\mathbf{VS}}_i$, V2 absorbs $\gamma_{h,i}$ into the exponent as a scalar log-space shift, i.e., $\bar{x}_{h,i} + \log \gamma_{h,i}$, inside FP32 online softmax (\S\ref{subsec:fused-attn}), avoiding extra memory copies and vector multiplications on $\mathbf{VS}_i$ while preventing low-precision overflow when $\gamma_{h,i}$ is large.

\subsection{GPU-Centric Cache Management via CLOCK Replacement Policy}
\label{subsec:gpu-clock}

V1's asynchronous CPU-managed cache works well when the batch size is large enough for GPU attention to mask CPU-side latency. As batch sizes or contexts shrink, however, the host round-trip (transferring retrieved cluster IDs to the CPU buffer manager over PCIe and waiting for CPU threads to resolve hits and misses) accounts for a substantial fraction of per-layer attention latency (e.g., $>20\%$ at $120\text{K}$ context for batch sizes below $4$ on 8B models). Moreover, CPU involvement on the critical execution path requires host--device synchronization at every layer, creating pipeline bubbles and preventing the full decoding step from being captured by CUDA Graphs~\citep{cudagraph}. These limitations motivate moving cache management entirely onto the GPU.

Directly implementing LRU on the GPU is ineffective, as maintaining a global doubly-linked list conflicts with the GPU's SIMT execution model and causes severe lock contention. We instead adopt the CLOCK algorithm~\citep{corbato}, which replaces the linked list with a per-cluster $1$-bit reference flag and a circular clock pointer. Requiring only bit operations and atomic pointer advances, CLOCK is naturally parallelizable on the GPU. Moreover, owing to the strong temporal locality of important tokens across decoding steps, relaxing exact LRU recency to CLOCK has negligible impact on cache hit rates (\S\ref{subsec:eval-cache}).

\begin{algorithm}[h]
\caption{Parallel GPU CLOCK Cache Management}
\label{alg:gpu-clock}
\small
\begin{algorithmic}[1]
  \REQUIRE Retrieved cluster IDs $\mathcal{K}$; Cluster Mapping Table $T[0..N{-}1]$; block occupancy array $\texttt{block\_status}[0..C{-}1]$; shared circular pointer \texttt{clock\_pointer}; free block count in GPU cache \texttt{n\_free}.
  \ENSURE Hit GPU block IDs \texttt{hit\_blocks}, miss CPU block indices \texttt{miss\_blocks}, and newly allocated GPU block IDs for missed clusters \texttt{alloc\_blocks}.

  \AlgSection{Phase 1: Parallel cache table lookup (one thread block per group)}
  \STATE $M \gets \emptyset$;\quad $\texttt{n\_need} \gets 0$ \COMMENT{missed clusters and blocks needed}
  \FOR{each cluster $c \in \mathcal{K}$ \textbf{in parallel}}
    \IF{$T[c].\texttt{in\_cache}$}
      \STATE $T[c].\texttt{ref\_bit} \gets 1$;\quad append $T[c].\texttt{gpu\_blocks}$ to \texttt{hit\_blocks} \COMMENT{atomic append}
    \ELSE
      \STATE append $T[c].\texttt{cpu\_blocks}$ to \texttt{miss\_blocks} \COMMENT{atomic append}
      \STATE $M \gets M \cup \{c\}$;\quad $\texttt{n\_need} \gets \texttt{n\_need} + T[c].\texttt{n\_blocks}$ \COMMENT{atomic update}
    \ENDIF
  \ENDFOR
  \STATE $\texttt{sync\_threads}()$; $\quad$ \textbf{if} $\texttt{n\_need} = 0$ \textbf{then return}

  \AlgSection{Phase 2: Warp-batched parallel CLOCK eviction}
  \WHILE{$\texttt{n\_free} < \texttt{n\_need}$}
    \STATE $\texttt{base} \gets \texttt{warp\_atomicAdd}(\texttt{clock\_pointer}, 32)$ \COMMENT{lane 0 claims 32-slot window \& broadcasts}
    \STATE $\texttt{pos} \gets (\texttt{base} + \texttt{lane\_id}) \bmod N$
    \IF[per-cluster lock]{$T[\texttt{pos}].\texttt{in\_cache}$ \AND $\texttt{atomicCAS}(T[\texttt{pos}].\texttt{lock}, 0, 1) = 0$}
      \IF{$T[\texttt{pos}].\texttt{in\_cache}$ \AND $T[\texttt{pos}].\texttt{ref\_bit} = 1$}
        \STATE $T[\texttt{pos}].\texttt{ref\_bit} \gets 0$ \COMMENT{second chance}
      \ELSIF[double-check under lock]{$T[\texttt{pos}].\texttt{in\_cache}$}
        \STATE $T[\texttt{pos}].\texttt{in\_cache} \gets \mathrm{false}$ \COMMENT{evict cluster}
        \STATE $\texttt{block\_status}[b] \gets 0\ \forall b \in T[\texttt{pos}].\texttt{gpu\_blocks}$;\quad $\texttt{atomicAdd}(\texttt{n\_free}, T[\texttt{pos}].\texttt{n\_blocks})$
      \ENDIF
      \STATE $\texttt{unlock}(T[\texttt{pos}].\texttt{lock})$
    \ENDIF
  \ENDWHILE
  \STATE $\texttt{sync\_threads}()$

  \AlgSection{Phase 3: Lock-free block allocation and logical admission}
  \STATE Parallel scan $\texttt{block\_status}[0..C{-}1]$ to claim \texttt{n\_need} free blocks into \texttt{alloc\_blocks}.
  \STATE $\texttt{sync\_threads}()$
  \FOR{each missed cluster $c \in M$ \textbf{in parallel}}
    \STATE assign $T[c].\texttt{n\_blocks}$ IDs from \texttt{alloc\_blocks} to $T[c].\texttt{gpu\_blocks}$
    \STATE $T[c].\texttt{in\_cache} \gets \mathrm{true}$;\quad $T[c].\texttt{ref\_bit} \gets 1$
  \ENDFOR
\end{algorithmic}
\end{algorithm}

To support fully GPU-resident cache management, \method{} stores the Cluster Mapping Table and all cache metadata in GPU memory, whose footprint is negligible compared with that of the KV cache. We fuse the entire cache-management pipeline, including table lookup, cluster eviction, and block allocation, into a single parallel CUDA kernel (Algorithm~\ref{alg:gpu-clock}) that assigns one thread block to each of the $\text{batch\_size} \times \text{kv\_head}$ independent groups. Within each thread block, threads inspect the retrieved clusters in parallel, checking their residency status (hit or miss), updating reference bits, and writing block indices without locking. When misses exceed the available free blocks, each warp claims a contiguous range of clusters by advancing the shared \texttt{clock\_pointer} in warp-sized strides rather than per thread, reducing atomic contention on the pointer while enabling coalesced parallel scanning of clusters. Upon finding an evictable cluster, the thread acquires a \emph{per-cluster} \texttt{atomicCAS} lock rather than a group-wide lock, allowing multiple threads to evict different clusters concurrently. Moreover, by keeping all control state on the GPU, the CLOCK kernel eliminates host synchronization and enables full-path CUDA Graph capture during decoding, reducing kernel launch overhead.

\subsection{Fused Sparse Attention}
\label{subsec:fused-attn}

Decoding-stage attention is memory-bandwidth bound, making HBM traffic a key determinant of latency. Since standard FlashAttention~\citep{flash2} kernels do not support fine-grained block-level masking, V1 must first gather scattered KV blocks into a contiguous Execution Buffer before computing attention. Furthermore, because estimation-zone attention differs from standard attention, V1 launches two separate attention kernels and merges their outputs, incurring additional kernel-launch overhead and memory traffic. \method{} addresses both limitations with a unified, parameterized attention formulation. It eliminates intermediate HBM copies by directly accessing scattered KV blocks through their indices, masking block padding on the fly, and computing attention tile by tile on Tensor Cores within a single online-softmax kernel.

Specifically, we formulate both standard and estimated attention using a unified entry-wise representation over a sequence of triples $\{(\ell_k, \mathbf{u}_k, w_k)\}$, where $\ell_k$ is a scalar logit, $\mathbf{u}_k \in \mathbb{R}^d$ is a value vector, and $w_k \ge 0$ is a denominator weight:
\begin{equation}
  \operatorname{Attn}\!\left(\{(\ell_k, \mathbf{u}_k, w_k)\}\right)
  = \frac{\sum_k e^{\ell_k}\, \mathbf{u}_k}{\sum_k w_k\, e^{\ell_k}}.
  \label{eq:abstract-attn}
\end{equation}
For an exact token $t$, setting $(\ell_t, \mathbf{u}_t, w_t) = (x_{h,t},\, \mathbf{V}_t,\, 1)$ recovers standard attention: $\frac{\sum_t e^{x_{h,t}} \mathbf{V}_t}{\sum_t e^{x_{h,t}}}$. For an estimated cluster $i$, setting $(\ell_i, \mathbf{u}_i, w_i) = (\bar{x}_{h,i} + \log \gamma_{h,i},\, \mathbf{VS}_i,\, s_i)$ recovers second-order estimated attention: $\frac{\sum_i e^{\bar{x}_{h,i} + \log \gamma_{h,i}} \mathbf{VS}_i}{\sum_i s_i\, e^{\bar{x}_{h,i} + \log \gamma_{h,i}}}$. Combining the exact tokens from the steady and retrieved zones, denoted by $T$, with the estimated clusters, denoted by $E$, gives the unified attention output:
\begin{equation}
  \mathbf{O}_h^{\text{V2}} =
  \frac{\sum_{t\in T} e^{x_{h,t}} \mathbf{V}_t \;+\; \sum_{i\in E} e^{\bar{x}_{h,i} + \log \gamma_{h,i}} \mathbf{VS}_i}
       {\sum_{t\in T} e^{x_{h,t}} \;+\; \sum_{i\in E} s_i\, e^{\bar{x}_{h,i} + \log \gamma_{h,i}}}.
  \label{eq:unified}
\end{equation}
To handle internal fragmentation caused by mapping variable-sized clusters to fixed-size blocks, we mask unused token positions in tail blocks directly by setting $w_k = 0$ and $\ell_k = -\infty$. This unified formulation allows exact-token and estimated-cluster entries to be processed within the same attention kernel.

The kernel reduces HBM traffic by tiling query heads that share a KV head and streaming steady-zone tokens, GPU-cached blocks, pinned CPU miss blocks, and estimation-zone cluster metadata directly into shared memory for attention computation. GPU-resident KV blocks (steady tokens and cache hits) are transferred asynchronously through L2 while bypassing L1 using \texttt{cp.async.cg}. Since each KV block is consumed only once per decoding step, bypassing L1 avoids cache pollution and preserves L1 capacity for frequently accessed cluster metadata, indices, and centroid logits. In contrast, pinned host miss blocks are loaded through L1 using \texttt{cp.async.ca}, enabling request coalescing and cache-line reuse across threads within a tile, thereby improving effective PCIe read efficiency.

For the estimation zone, the kernel reuses the centroid scores $\bar{x}_{h,i}$ computed during TopK selection, skipping redundant $\mathbf{Q}\mathbf{K}^T$ operations. Unlike individual token values, each cluster's value sum $\mathbf{VS}_i$ aggregates roughly $16$ value vectors and thus has a much larger magnitude. As a result, even a small attention weight $a$ can produce a non-negligible contribution $a \cdot \mathbf{VS}_i$, yet directly downcasting $a$ to FP16/BF16 for Tensor Core matrix multiplication can cause underflow or substantial precision loss. \method{} addresses this by decomposing each attention weight $a$ into a primary low-precision part $a_{\text{hi}}$ and a scaled residual $(a - a_{\text{hi}})\cdot \alpha$ (with $\alpha = 2^{24}$ for FP16 and $\alpha = 1$ for BF16). The kernel computes two multiplications on Tensor Cores and rescales the residual contribution in FP32, preserving the precision of small attention weights.

\method{} partitions the unified sequence of exact tokens and estimated clusters for each $(\text{batch\_idx}, \text{kv\_head})$ group into multiple KV splits, assigning one thread block per split. The number of splits is dynamically determined based on the GPU's SM count and the total tile workload, balancing SM utilization against reduction overhead by ensuring sufficient tiles per split. Each thread block computes a partial attention output $\mathbf{O}^{(s)}$ and its corresponding log-sum-exp $L^{(s)}$. A parallel multi-warp merge kernel then combines these partial results via $L = \log\sum_s e^{L^{(s)}}$ and $\mathbf{O} = \sum_s e^{L^{(s)} - L} \mathbf{O}^{(s)}$.

Finally, concurrent execution of multiple thread blocks introduces a cache-safety hazard: a cache block allocated to accommodate a new miss may still be accessed as a hit by another thread block. \method{} avoids this race by having partial-attention thread blocks stage incoming miss blocks in a small, layer-shared GPU admission buffer. The merge kernel commits these blocks to the GPU Block Cache only after all partial attention computations have completed, ensuring that existing cache entries are not overwritten before their reads finish. Algorithm~\ref{alg:fused-attn} provides an overview of the fused sparse attention kernel. Readers can refer to our repository for further implementation details.

\begin{algorithm}[h]
\caption{Fused Sparse Attention}
\label{alg:fused-attn}
\small
\begin{algorithmic}[1]
  \REQUIRE Query group $\mathbf{Q}$ that shares one KV head; steady tokens $(\mathbf{K}_{\text{st}}, \mathbf{V}_{\text{st}})$; GPU Block Cache $G$ and \texttt{hit\_blocks}; pinned CPU KV $H$ and \texttt{miss\_blocks}; newly allocated GPU block IDs for missed clusters \texttt{alloc\_blocks}; estimation clusters $E$ with centroid scores $\bar{x}_i$, key variance $\tilde{\boldsymbol{\sigma}}_i^2 = \boldsymbol{\sigma}_i^2 / (2d)$, cluster size $s_i$, and value sum $\mathbf{VS}_i$; layer-shared staging buffer $A$; dynamic split count $S$.
  \ENSURE Attention output $\mathbf{O}$ and updated GPU Block Cache $G$.

  \AlgSection{Stage 1: Fused partial attention ($S$ thread blocks in parallel)}
  \STATE Partition $\{\text{steady tokens}, \texttt{hit\_blocks}, \texttt{miss\_blocks}, E\}$ into $S$ splits
  \FOR[one thread block per split]{each split $s \in [0, S)$ \textbf{in parallel}}
    \STATE $m \gets -\infty$;\quad $Z \gets 0$;\quad $\mathbf{O}^{(s)} \gets \mathbf{0}$ \COMMENT{FP32 online-softmax state}
    \FOR{each tile $B$ in split $s$}
      \IF{$B$ is a normal tile (i.e., steady, hit, or miss)}
        \STATE Load $(\mathbf{K}_B, \mathbf{V}_B) \to \text{SMEM}$ via \texttt{cp.async.cg} (GPU hit) or \texttt{cp.async.ca} (CPU miss)
        \STATE \textbf{if} $B$ is a CPU miss \textbf{then} stage $(\mathbf{K}_B, \mathbf{V}_B)$ into admission buffer $A$
        \STATE $\ell \gets \mathbf{Q} \mathbf{K}_B^\top / \sqrt{d}$;\quad $\mathbf{U}_B \gets \mathbf{V}_B$;\quad $w \gets 1$ \COMMENT{padded tokens: $\ell \gets -\infty,\, w \gets 0$}
      \ELSE[estimation-zone tile]
        \STATE Load $(\tilde{\boldsymbol{\sigma}}_B^2, \mathbf{VS}_B) \to \text{SMEM}$ via \texttt{cp.async.cg};\quad load scalars $(s_B, \bar{x}_B) \to \text{Registers}$
        \STATE $\ell \gets \bar{x}_B + \log\!\bigl(1 + (\mathbf{Q} \odot \mathbf{Q})(\tilde{\boldsymbol{\sigma}}_B^2)^\top\bigr)$;\quad $\mathbf{U}_B \gets \mathbf{VS}_B$;\quad $w \gets s_B$
      \ENDIF
      \STATE Update $(m, Z, \mathbf{O}^{(s)})$ using $(\ell, w)$ via FP32 online softmax;\quad $a \gets e^{\ell - m}$
      \IF{$B$ is a normal tile (i.e., steady, hit, or miss)}
        \STATE $\mathbf{O}^{(s)} \gets \mathbf{O}^{(s)} + a\, \mathbf{U}_B$
      \ELSE[split weights for precision on large $\mathbf{VS}_B$]
        \STATE $a_{\text{hi}} \gets \mathrm{cast}(a)$;\quad $a_{\text{lo}} \gets \mathrm{cast}\bigl((a - a_{\text{hi}})\cdot \alpha\bigr)$
        \STATE $\mathbf{O}^{(s)} \gets \mathbf{O}^{(s)} + a_{\text{hi}}\, \mathbf{U}_B + a_{\text{lo}}\, \mathbf{U}_B / \alpha$
      \ENDIF
    \ENDFOR
    \STATE Save partial output $\mathbf{O}^{(s)} \gets \mathbf{O}^{(s)} / Z$ and log-sum-exp $L^{(s)} \gets m + \log Z$
  \ENDFOR

  \AlgSection{Stage 2: Parallel partial-output merge and cache commit (after all $S$ splits finish)}
  \STATE $L \gets \log \sum_{s=0}^{S-1} e^{L^{(s)}}$;\quad $\mathbf{O} \gets \sum_{s=0}^{S-1} e^{L^{(s)} - L}\, \mathbf{O}^{(s)}$
  \STATE Commit staged miss blocks from $A$ into $G[\texttt{alloc\_blocks}]$
\end{algorithmic}
\end{algorithm}

\subsection{Other System Optimizations}
\label{subsec:sys-opt}

Beyond the execution kernel improvements, \method{} introduces three memory-management optimizations across the GPU--CPU hierarchy to maximize hardware utilization and eliminate avoidable overhead. First, \method{} performs \emph{adaptive KV offloading} by comparing the estimated footprint of the KV cache and buffers against available GPU memory before decoding. When GPU capacity is sufficient (e.g., at small batch sizes or context lengths), it retains the entire KV cache in GPU memory and executes fused sparse attention directly on GPU, avoiding PCIe transfer bottlenecks and cache-management overhead altogether. Second, when offloading is required, \method{} replaces V1's fixed cache ratio with \emph{dynamic cache allocation}, automatically assigning remaining free HBM to the GPU Block Cache so that available memory is fully utilized to maximize hit rates and reduce PCIe traffic. Third, to accelerate the allocation of large host-resident pinned buffers, \method{} replaces standard 4\,KB pinned allocations with \emph{hugepage-backed pinned memory}, allocating 2\,MB-aligned memory via Linux transparent hugepages and registering it for GPU zero-copy access. By reducing the number of OS pages to pin and map by up to $512\times$, this design accelerates host buffer allocation by $7\text{--}8\times$ while lowering address-translation (TLB) overhead during PCIe reads.

\section{Evaluation}
\label{sec:eval}

We evaluate \method{} against RetroInfer and full attention to assess both the end-to-end accuracy gains from second-order estimation and the improvements in decoding efficiency. We first describe the experimental setup (\S\ref{subsec:eval-setup}), then present model accuracy results alongside visualizations of estimation quality (\S\ref{subsec:eval-accuracy}), and finally evaluate inference efficiency, including the speedups from GPU-side CLOCK cache management, fused sparse attention, and end-to-end decoding throughput (\S\ref{subsec:eval-efficiency}).

\subsection{Experimental Setup}
\label{subsec:eval-setup}

We run experiments on a VM server equipped with NVIDIA A100 GPUs (80GB memory) and an AMD EPYC 7V12 CPU (1.7TB memory). It has 4 NUMA nodes (12 cores / 24 threads each). The GPU and CPU are linked via PCIe 4.0 ($\times$16), with a unidirectional bandwidth of 32GB/s. The server runs Ubuntu 22.04 with CUDA 13.0 and PyTorch 2.9. 

\paragraph{Models.}
We evaluate \method{} on four open-weight LLMs: Llama3.1-8B~\citep{llama3.1}, Qwen2.5-7B~\citep{qwen2.5}, Llama3-8B-1048K~\citep{llama3-8B-1048k}, and Qwen2.5-72B~\citep{qwen2.5-72b}. Llama3.1-8B, Qwen2.5-7B, and Qwen2.5-72B support context lengths up to $128\text{K}$ tokens, whereas Llama3-8B-1048K supports up to $1048\text{K}$ tokens. Unless otherwise specified, all 7B/8B models run on a single A100 GPU, while Qwen2.5-72B runs across eight A100 GPUs with layers evenly partitioned.

\paragraph{Benchmarks.}
For end-to-end accuracy evaluation, we use two representative long-context benchmarks: RULER~\citep{ruler}, which spans $13$ tasks (such as aggregation and question answering) with $200$ examples per task at $128\text{K}$ context, and LongBench~\citep{longbench}, which covers diverse realistic tasks (such as few-shot learning) with $5\text{K}\text{--}15\text{K}$ context lengths. Unless otherwise noted, inference efficiency is evaluated on Needle-in-a-Haystack (NIAH)~\citep{needle} with Llama3-8B-1048K, as it allows flexible construction of test inputs at arbitrary context lengths; results on other datasets and models exhibit similar trends and are omitted for brevity.

\paragraph{Parameters.}
\method{} uses the same parameter settings as V1. The steady zone contains $4+64$ tokens for the initial attention sinks and recent local window, the retrieval budget is set to $1.8\%$, and the estimation zone covers $23.2\%$ of all clusters, so the three zones together span roughly $25\%$ of the context. For segmented clustering, we use $8\text{K}$-token segments with $10$ $k$-means iterations, setting the number of centroids automatically to maintain an average cluster size of $16$ tokens. For the GPU Block Cache, the capacity is dynamically sized to utilize all available GPU memory, and the block size is fixed at $2\,\text{KB}$ ($8$ tokens of $128$-dimensional BF16 vectors).

\subsection{Model Accuracy}
\label{subsec:eval-accuracy}

\paragraph{End-to-end accuracy.}
Table~\ref{tab:quality} compares the end-to-end accuracy of full attention, V1 without estimation, V1's first-order estimation, and V2's second-order estimation across four models on RULER and LongBench. Without fetching extra KV tokens, \method{} narrows the average accuracy gap to full attention by $31.8\%$ on RULER and $80.6\%$ on LongBench relative to V1, demonstrating the effectiveness of the second-order correction.

\begin{table}[h]
  \centering\small
  \caption{Comparison of end-to-end accuracy on RULER-128K and LongBench. V2 consistently narrows the remaining accuracy gap between V1 and full attention.}
  \label{tab:quality}
  \begin{tabular}{@{}l cccc c cccc@{}}
    \toprule
    \multirow{2}{*}[-2pt]{Model} & \multicolumn{4}{c}{RULER} & & \multicolumn{4}{c}{LongBench}\\
    \cmidrule(lr){2-5}\cmidrule(l){7-10}
    & \textit{Full Attn.} & w/o Est. & V1 (1st) & V2 (2nd) & & \textit{Full Attn.} & w/o Est. & V1 (1st) & V2 (2nd)\\
    \midrule
    Llama3.1-8B     & \textit{75.66} & 71.73 & 74.88 & \textbf{75.15} & & \textit{38.38} & 37.67 & \textbf{38.37} & \textbf{38.37}\\
    Qwen2.5-7B       & \textit{68.13} & 64.72 & 67.21 & \textbf{68.00} & & \textit{36.24} & 35.34 & 35.87 & \textbf{36.22}\\
    Llama3-8B-1048K & \textit{79.00} & 77.34 & \textbf{77.39} & 77.35 & & \textit{33.11} & 32.44 & 32.77 & \textbf{33.06}\\
    Qwen2.5-72B      & \textit{83.90} & 82.12 & 83.31 & \textbf{83.53} & & \textit{39.74} & 39.19 & 39.22 & \textbf{39.58}\\
    \bottomrule
  \end{tabular}
\end{table}

\begin{figure}[h]
  \centering
  \includegraphics[width=.9\linewidth]{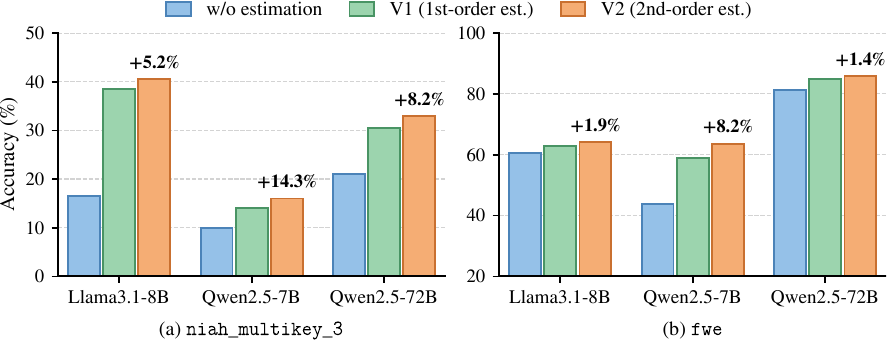}
  \caption{Comparison of end-to-end accuracy on two low-sparsity RULER tasks. Labels show V2's relative gains over V1; second-order estimation further improves accuracy across all models.}
  \label{fig:est-tasks}
\end{figure}

On low-sparsity tasks whose attention spreads more broadly across the context, the benefit is even more pronounced. Figure~\ref{fig:est-tasks} examines two representative low-sparsity RULER tasks, \texttt{niah\_multikey\_3} and \texttt{fwe}. First-order estimation delivers substantial gains over the baseline without estimation, showing that estimating non-retrieved clusters is essential for adapting sparse attention to dynamic sparsity when a fixed retrieval budget is insufficient. Beyond this, V2's second-order correction brings further notable gains across all models, achieving up to $8.2\%$ relative improvement on \texttt{fwe} and $14.3\%$ on \texttt{niah\_multikey\_3} over V1. These results confirm that correcting first-order underestimation matters most when non-retrieved clusters carry non-negligible attention weight.

\begin{figure}[h]
  \centering
  \begin{minipage}[b]{0.48\linewidth}
    \centering
    \includegraphics[width=\linewidth]{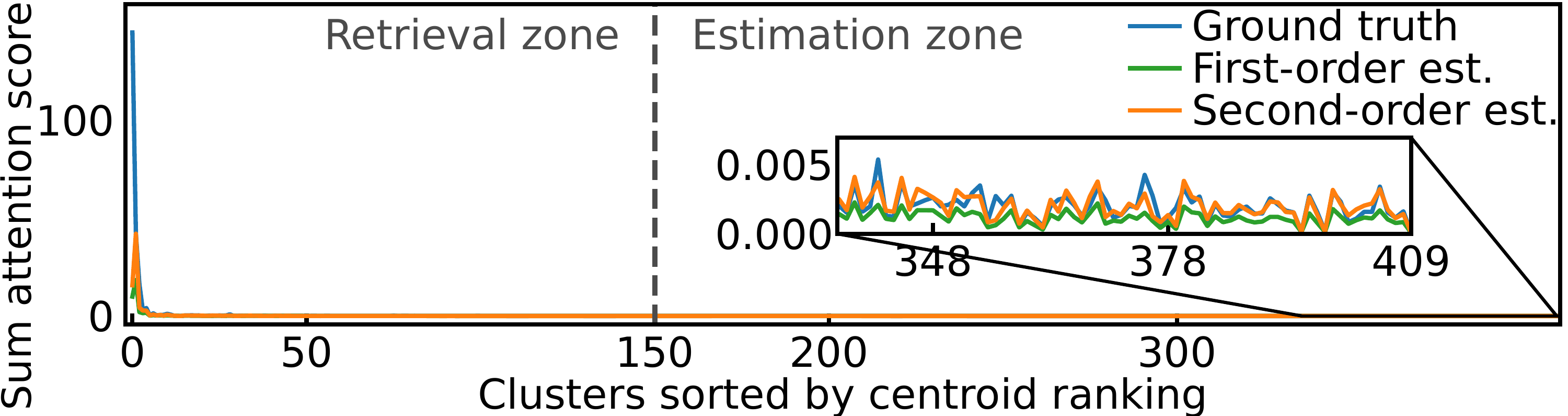}\\[2pt]
    {\small (a) Llama3.1-8B, \texttt{fwe}, Layer 16, Head 10}
  \end{minipage}\hfill
  \begin{minipage}[b]{0.48\linewidth}
    \centering
    \includegraphics[width=\linewidth]{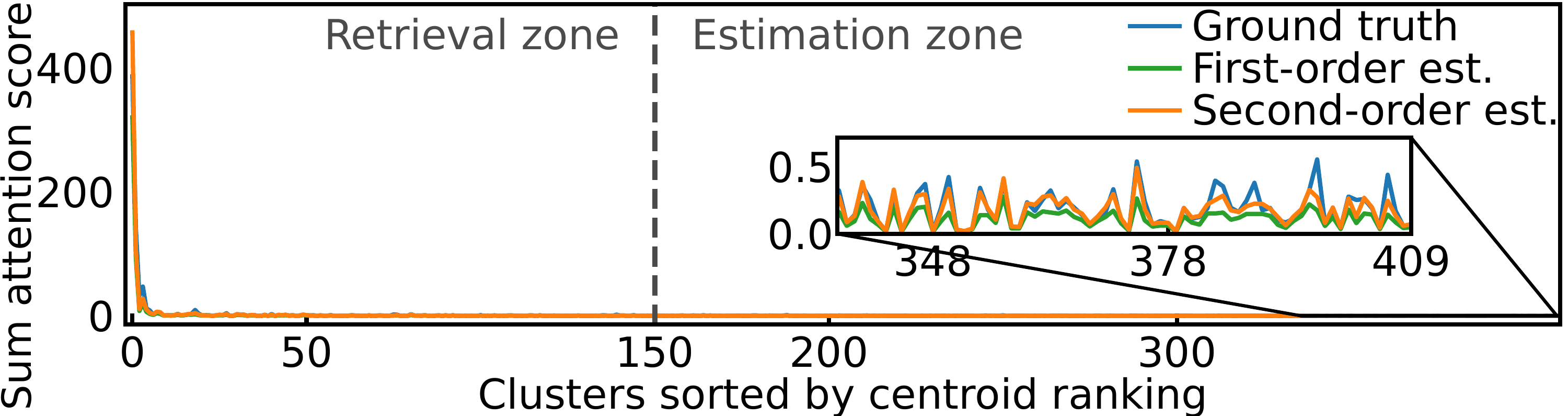}\\[2pt]
    {\small (b) Llama3.1-8B, \texttt{qa\_1}, Layer 8, Head 16}
  \end{minipage}\\[6pt]
  \begin{minipage}[b]{0.48\linewidth}
    \centering
    \includegraphics[width=\linewidth]{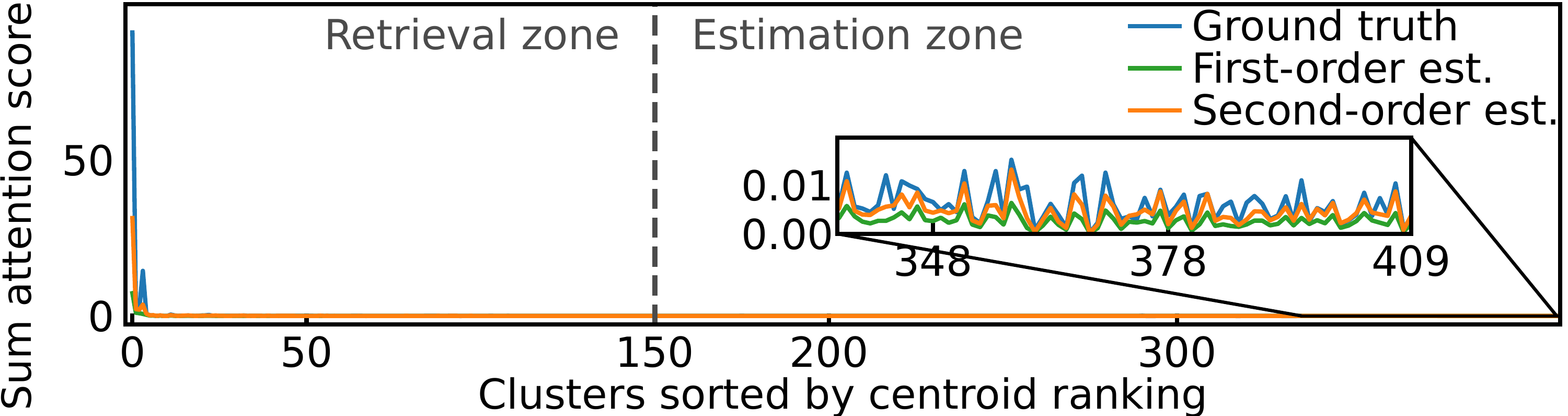}\\[2pt]
    {\small (c) Qwen2.5-7B, \texttt{fwe}, Layer 14, Head 24}
  \end{minipage}\hfill
  \begin{minipage}[b]{0.48\linewidth}
    \centering
    \includegraphics[width=\linewidth]{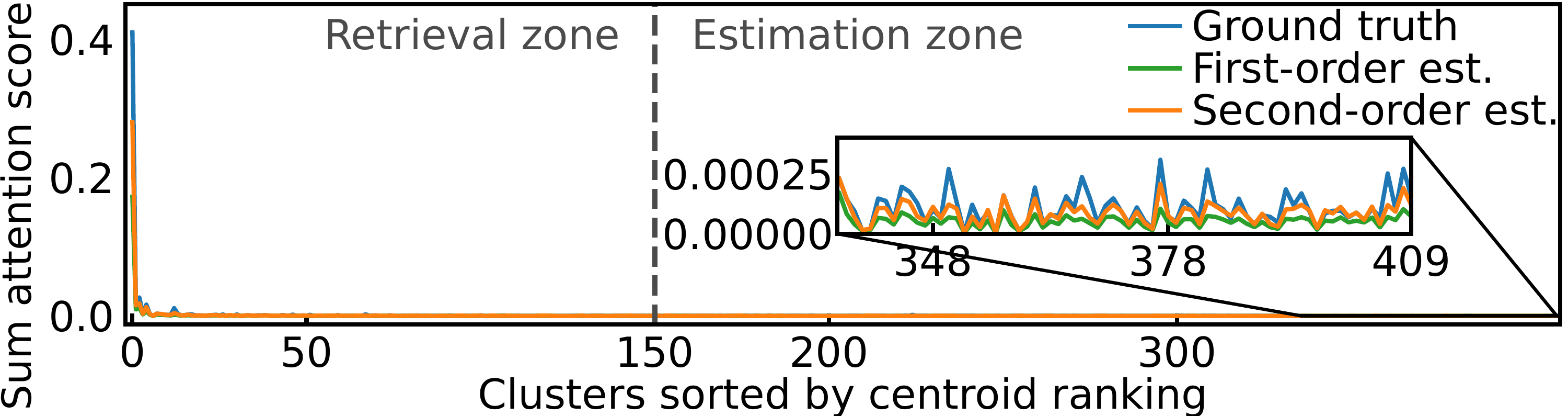}\\[2pt]
    {\small (d) Qwen2.5-7B, \texttt{qa\_1}, Layer 6, Head 10}
  \end{minipage}
  \caption{Estimation quality across different models, tasks, layers, and heads. The second-order correction consistently improves estimation accuracy over the first-order estimation, achieving a closer fit to the ground-truth attention scores.}
  \label{fig:est-vis}
\end{figure}

\paragraph{Estimation quality visualization.}
To better understand how second-order estimation improves accuracy, Figure~\ref{fig:est-vis} visualizes cluster attention-score distributions at 128K context across different models, tasks, layers, and heads. Across these cases, within-cluster key dispersion causes V1's first-order estimate to systematically underestimate the ground truth throughout the estimation zone. Incorporating diagonal variance brings the estimated curve back into close alignment with the ground truth, providing a fine-grained explanation for the end-to-end accuracy gains in Table~\ref{tab:quality} and Figure~\ref{fig:est-tasks}.

\subsection{Inference Efficiency}
\label{subsec:eval-efficiency}

We next evaluate the runtime efficiency of \method{}'s GPU-centric execution pipeline, isolating the GPU CLOCK cache management kernel and the fused sparse attention kernel before analyzing their combined impact on end-to-end decoding throughput.

\subsubsection{GPU-Side CLOCK Cache Management}
\label{subsec:eval-cache}

We replay identical real TopK cluster IDs and sizes recorded across all layers and $100$ decoding steps of Llama3-8B-1048K on NIAH (using the first $10$ steps as warm-up) to fairly compare the efficiency of V1's CPU LRU management and V2's GPU CLOCK management. V1 decouples cache lookup from cache update and executes LRU updates asynchronously to overlap them with GPU attention computation; we therefore report two separate latencies for V1. The first measures the synchronous device-to-host (D2H) transfer of retrieved cluster IDs and CPU table lookup, while the value in parentheses reports the asynchronous LRU update latency. In contrast, V2 measures the complete on-GPU CLOCK kernel, covering lookup, eviction, and block allocation. Table~\ref{tab:cache} summarizes the results with a fixed GPU Block Cache size equal to $5\%$ of the input context's KV cache across varying context lengths and batch sizes; comprehensive results across additional models, datasets, and cache sizes are presented in Appendix~\ref{app:cache} and exhibit similar trends.

\begin{table}[!htb]
  \centering\footnotesize
  \caption{Per-layer average cache management latency ($\mu$s) and miss ratio (\%) on Llama3-8B-1048K (NIAH, $5\%$ GPU Block Cache size). The results are averaged over three independent runs. V1 reports synchronous D2H transfer plus CPU lookup latency with asynchronous LRU update latency in parentheses; Speedup reports V2's gain over V1's lookup-only latency and total latency (in parentheses). V2's GPU CLOCK consistently outperforms V1 across all workloads with nearly identical miss ratios.}
  \label{tab:cache}
  \setlength{\tabcolsep}{4.5pt}
  \begin{tabular}{@{}l ccc cc@{}}
    \toprule
    \multirow{2}{*}[-2pt]{Batch size / Context len} & \multicolumn{3}{c}{Latency ($\mu$s)} & \multicolumn{2}{c}{Block Miss Ratio (\%)}\\
    \cmidrule(lr){2-4}\cmidrule(l){5-6}
    & V1 (CPU) & V2 (GPU) & \textit{Speedup} & V1 (LRU) & V2 (CLOCK)\\
    \midrule
    B1 / 30K & \makebox[2.45em][r]{121.8}\,\makebox[4.15em][l]{(+71.2)} & 19.5 & \cellcolor{speedBlue!39}\makebox[2.45em][r]{\textit{6.26$\times$}}\,\makebox[3.55em][l]{\textit{(9.90$\times$)}} & 5.22 & 5.73\\
    B4 / 30K & \makebox[2.45em][r]{124.9}\,\makebox[4.15em][l]{(+70.8)} & 21.2 & \cellcolor{speedBlue!37}\makebox[2.45em][r]{\textit{5.90$\times$}}\,\makebox[3.55em][l]{\textit{(9.25$\times$)}} & 5.22 & 5.72\\
    B16 / 30K & \makebox[2.45em][r]{125.3}\,\makebox[4.15em][l]{(+105.8)} & 21.5 & \cellcolor{speedBlue!37}\makebox[2.45em][r]{\textit{5.83$\times$}}\,\makebox[3.55em][l]{\textit{(10.75$\times$)}} & 5.22 & 5.73\\
    \midrule
    B1 / 120K & \makebox[2.45em][r]{122.8}\,\makebox[4.15em][l]{(+70.7)} & 29.7 & \cellcolor{speedBlue!24}\makebox[2.45em][r]{\textit{4.13$\times$}}\,\makebox[3.55em][l]{\textit{(6.51$\times$)}} & 4.77 & 4.91\\
    B4 / 120K & \makebox[2.45em][r]{124.8}\,\makebox[4.15em][l]{(+108.4)} & 31.4 & \cellcolor{speedBlue!23}\makebox[2.45em][r]{\textit{3.97$\times$}}\,\makebox[3.55em][l]{\textit{(7.43$\times$)}} & 4.77 & 4.91\\
    B16 / 120K & \makebox[2.45em][r]{179.4}\,\makebox[4.15em][l]{(+252.2)} & 36.2 & \cellcolor{speedBlue!30}\makebox[2.45em][r]{\textit{4.96$\times$}}\,\makebox[3.55em][l]{\textit{(11.93$\times$)}} & 4.77 & 4.91\\
    \midrule
    B1 / 1M & \makebox[2.45em][r]{156.4}\,\makebox[4.15em][l]{(+331.1)} & 97.3 & \cellcolor{speedBlue!5}\makebox[2.45em][r]{\textit{1.61$\times$}}\,\makebox[3.55em][l]{\textit{(5.01$\times$)}} & 8.15 & 8.47\\
    B4 / 1M & \makebox[2.45em][r]{270.4}\,\makebox[4.15em][l]{(+607.6)} & 116.7 & \cellcolor{speedBlue!10}\makebox[2.45em][r]{\textit{2.32$\times$}}\,\makebox[3.55em][l]{\textit{(7.52$\times$)}} & 8.15 & 8.48\\
    B16 / 1M & \makebox[2.45em][r]{715.9}\,\makebox[4.15em][l]{(+1716.9)} & 216.1 & \cellcolor{speedBlue!18}\makebox[2.45em][r]{\textit{3.31$\times$}}\,\makebox[3.55em][l]{\textit{(11.26$\times$)}} & 8.15 & 8.42\\
    \bottomrule
  \end{tabular}
\end{table}

Table~\ref{tab:cache} shows that V2's GPU-side CLOCK outperforms V1's CPU-side LRU across all contexts and batch sizes, regardless of whether V1's asynchronous update latency is included, while maintaining nearly identical miss ratios. At shorter contexts ($30\text{K}\text{--}120\text{K}$), V2 accelerates cache management by $4.0(6.5)\text{--}6.3(11.9)\times$. In this regime, actual lookup workload is small and V1 is dominated by fixed host overheads from synchronous D2H transfers and CPU thread-pool synchronization, whereas executing CLOCK entirely on-GPU inside a CUDA Graph eliminates both.

At $1\text{M}$ context, V2's speedup over V1's lookup-only path narrows to $1.6\text{--}3.3\times$. This can be attributed to two factors. First, larger workloads make table lookup dominate runtime, shrinking the relative contribution of V1's fixed host overhead that V2 eliminates. Second, unlike V1, which defers LRU updates asynchronously, V2 performs eviction and block allocation synchronously before attention, as executing these operations on the GPU would compete with attention kernels for compute and memory resources. In addition, pre-allocating cache blocks upfront enables the fused attention kernel (\S\ref{subsec:fused-attn}) to admit missed blocks into the GPU Block Cache in a single pass, avoiding V1's extra post-attention copy kernel launch. Despite including this upfront overhead, V2 achieves lower latency than V1's lookup-only path across all 1M-context workloads and scales better with concurrency. Increasing the batch size from $B=1$ to $B=16$ increases V1's lookup latency by $4.6\times$ (and total latency by $5.0\times$) due to CPU thread saturation, whereas V2's latency grows by only $2.2\times$. Moreover, once attention latency is substantially shortened by V2's fused kernel (\S\ref{subsec:eval-fused}), V1's deferred cache update latency can no longer be hidden and spills onto the critical path. 

Overall, \method{}'s GPU-side CLOCK management significantly accelerates cache operations, eliminates host synchronization, scales gracefully, and enables fused execution with full CUDA Graph capture, all with negligible impact on the cache miss ratio.

\subsubsection{Fused Sparse Attention}
\label{subsec:eval-fused}

We compare single-layer attention latency among \emph{Full FlashAttention}~\citep{flash2}, \emph{V1}'s unfused sparse attention (separate gather copies with two FlashAttention kernels), and \emph{V2}'s fused sparse attention kernel on real NIAH cluster distributions. Table~\ref{tab:fused} reports results for Llama3-8B-1048K across $30\text{K}\text{--}1\text{M}$ contexts and multiple batch sizes, with cache miss ratios ranging from $0\%$ (all retrieved blocks hit in the GPU Block Cache) to $100\%$ (all retrieved blocks streamed over PCIe). Additional evaluations on Llama3.1-8B and Qwen2.5-7B exhibit similar trends and are provided in Appendix~\ref{app:fused}.

\begin{table}[!htb]
  \centering\footnotesize
  \caption{Single-layer attention latency ($\mu$s) on Llama3-8B-1048K (NIAH) across different cache miss ratios. The results are averaged over three independent runs. Both V1 and V2 outperform Full FlashAttention by reading far fewer KV tokens, while V2 eliminates intermediate HBM staging and consistently outperforms V1.}
  \label{tab:fused}
  \setlength{\tabcolsep}{6.5pt}
  \begin{tabular}{@{}l cccccc}
    \toprule
    & \multicolumn{6}{c}{Cache Miss Ratio}\\
    \cmidrule(l){2-7}
    Method & 0\% & 5\% & 10\% & 20\% & 50\% & 100\%\\
    \midrule
    \multicolumn{7}{@{}l}{\textbf{\textit{B1/30K \hspace{0.5em}Full FlashAttention: 98.3\,$\boldsymbol{\mu}$s}}}\\
    V1 & 33.8 & 44.0 & 46.1 & 58.4 & 91.1 & 154.6\\
    V2 & 17.4 & 22.5 & 24.6 & 33.8 & 57.3 & 97.3\\
    \textit{Speedup (vs.\ V1)} & \cellcolor{speedBlue!18}\textit{1.94$\times$} & \cellcolor{speedBlue!18}\textit{1.95$\times$} & \cellcolor{speedBlue!17}\textit{1.87$\times$} & \cellcolor{speedBlue!14}\textit{1.73$\times$} & \cellcolor{speedBlue!11}\textit{1.59$\times$} & \cellcolor{speedBlue!11}\textit{1.59$\times$}\\
    \midrule
    \multicolumn{7}{@{}l}{\textbf{\textit{B4/30K \hspace{0.5em}Full FlashAttention: 309.2\,$\boldsymbol{\mu}$s}}}\\
    V1 & 57.3 & 74.8 & 85.0 & 124.9 & 229.4 & 411.6\\
    V2 & 27.6 & 38.9 & 47.1 & 84.0 & 180.2 & 332.8\\
    \textit{Speedup (vs.\ V1)} & \cellcolor{speedBlue!20}\textit{2.07$\times$} & \cellcolor{speedBlue!18}\textit{1.92$\times$} & \cellcolor{speedBlue!15}\textit{1.80$\times$} & \cellcolor{speedBlue!9}\textit{1.49$\times$} & \cellcolor{speedBlue!5}\textit{1.27$\times$} & \cellcolor{speedBlue!5}\textit{1.24$\times$}\\
    \midrule
    \multicolumn{7}{@{}l}{\textbf{\textit{B16/30K \hspace{0.5em}Full FlashAttention: 1169.4\,$\boldsymbol{\mu}$s}}}\\
    V1 & 159.7 & 201.7 & 237.6 & 396.3 & 795.6 & 1475.6\\
    V2 & 70.7 & 107.5 & 139.3 & 297.0 & 703.5 & 1275.9\\
    \textit{Speedup (vs.\ V1)} & \cellcolor{speedBlue!24}\textit{2.26$\times$} & \cellcolor{speedBlue!17}\textit{1.88$\times$} & \cellcolor{speedBlue!13}\textit{1.71$\times$} & \cellcolor{speedBlue!6}\textit{1.33$\times$} & \cellcolor{speedBlue!2}\textit{1.13$\times$} & \cellcolor{speedBlue!3}\textit{1.16$\times$}\\
    \midrule
    \multicolumn{7}{@{}l}{\textbf{\textit{B1/120K \hspace{0.5em}Full FlashAttention: 313.3\,$\boldsymbol{\mu}$s}}}\\
    V1 & 79.9 & 101.4 & 116.7 & 157.7 & 286.7 & 518.1\\
    V2 & 28.7 & 36.9 & 51.2 & 81.9 & 172.0 & 316.4\\
    \textit{Speedup (vs.\ V1)} & \cellcolor{speedBlue!34}\textit{2.79$\times$} & \cellcolor{speedBlue!33}\textit{2.75$\times$} & \cellcolor{speedBlue!24}\textit{2.28$\times$} & \cellcolor{speedBlue!18}\textit{1.93$\times$} & \cellcolor{speedBlue!13}\textit{1.67$\times$} & \cellcolor{speedBlue!12}\textit{1.64$\times$}\\
    \midrule
    \multicolumn{7}{@{}l}{\textbf{\textit{B4/120K \hspace{0.5em}Full FlashAttention: 1174.5\,$\boldsymbol{\mu}$s}}}\\
    V1 & 150.5 & 191.5 & 257.0 & 406.5 & 858.1 & 1621.0\\
    V2 & 71.7 & 88.1 & 141.3 & 272.4 & 655.4 & 1205.2\\
    \textit{Speedup (vs.\ V1)} & \cellcolor{speedBlue!21}\textit{2.10$\times$} & \cellcolor{speedBlue!22}\textit{2.17$\times$} & \cellcolor{speedBlue!16}\textit{1.82$\times$} & \cellcolor{speedBlue!9}\textit{1.49$\times$} & \cellcolor{speedBlue!6}\textit{1.31$\times$} & \cellcolor{speedBlue!7}\textit{1.34$\times$}\\
    \midrule
    \multicolumn{7}{@{}l}{\textbf{\textit{B16/120K \hspace{0.5em}Full FlashAttention: 4624.4\,$\boldsymbol{\mu}$s}}}\\
    V1 & 523.3 & 630.8 & 850.9 & 1386.5 & 2914.3 & 5472.3\\
    V2 & 208.9 & 293.9 & 526.3 & 1063.9 & 2612.2 & 4749.3\\
    \textit{Speedup (vs.\ V1)} & \cellcolor{speedBlue!29}\textit{2.50$\times$} & \cellcolor{speedBlue!22}\textit{2.15$\times$} & \cellcolor{speedBlue!12}\textit{1.62$\times$} & \cellcolor{speedBlue!6}\textit{1.30$\times$} & \cellcolor{speedBlue!2}\textit{1.12$\times$} & \cellcolor{speedBlue!3}\textit{1.15$\times$}\\
    \midrule
    \multicolumn{7}{@{}l}{\textbf{\textit{B1/1M \hspace{0.5em}Full FlashAttention: 2488.3\,$\boldsymbol{\mu}$s}}}\\
    V1 & 649.2 & 789.5 & 917.5 & 1369.1 & 2930.7 & 5574.7\\
    V2 & 118.8 & 163.8 & 294.9 & 580.6 & 1442.8 & 2591.7\\
    \textit{Speedup (vs.\ V1)} & \cellcolor{speedBlue!44}\textit{5.47$\times$} & \cellcolor{speedBlue!42}\textit{4.82$\times$} & \cellcolor{speedBlue!38}\textit{3.11$\times$} & \cellcolor{speedBlue!26}\textit{2.36$\times$} & \cellcolor{speedBlue!20}\textit{2.03$\times$} & \cellcolor{speedBlue!22}\textit{2.15$\times$}\\
    \midrule
    \multicolumn{7}{@{}l}{\textbf{\textit{B4/1M \hspace{0.5em}Full FlashAttention: 9851.9\,$\boldsymbol{\mu}$s}}}\\
    V1 & 1854.5 & 2067.5 & 2273.3 & 3560.4 & 7512.1 & 14038.0\\
    V2 & 386.1 & 578.6 & 1135.6 & 2257.9 & 5648.4 & 10268.7\\
    \textit{Speedup (vs.\ V1)} & \cellcolor{speedBlue!42}\textit{4.80$\times$} & \cellcolor{speedBlue!39}\textit{3.57$\times$} & \cellcolor{speedBlue!19}\textit{2.00$\times$} & \cellcolor{speedBlue!11}\textit{1.58$\times$} & \cellcolor{speedBlue!6}\textit{1.33$\times$} & \cellcolor{speedBlue!7}\textit{1.37$\times$}\\
    \midrule
    \multicolumn{7}{@{}l}{\textbf{\textit{B16/1M \hspace{0.5em}Full FlashAttention: 39307.3\,$\boldsymbol{\mu}$s}}}\\
    V1 & 6753.3 & 7247.9 & 7873.5 & 12465.1 & 26431.5 & 49735.7\\
    V2 & 1422.3 & 2296.8 & 4509.7 & 8971.3 & 22451.2 & 40978.4\\
    \textit{Speedup (vs.\ V1)} & \cellcolor{speedBlue!42}\textit{4.75$\times$} & \cellcolor{speedBlue!38}\textit{3.16$\times$} & \cellcolor{speedBlue!14}\textit{1.75$\times$} & \cellcolor{speedBlue!7}\textit{1.39$\times$} & \cellcolor{speedBlue!3}\textit{1.18$\times$} & \cellcolor{speedBlue!4}\textit{1.21$\times$}\\
    \bottomrule
  \end{tabular}
\end{table}

V2 achieves its largest speedup over V1 at $0\%$ misses ($1.9\text{--}5.5\times$, cutting latency by up to $81.7\%$), where all retrieved blocks reside in GPU HBM with no PCIe transfers required. At the $5\text{--}20\%$ miss ratios typical of real decoding, both V1 and V2 outperform Full FlashAttention by attending to only a small subset of tokens, thereby relieving GPU HBM bandwidth pressure. Within this range, V2 further delivers a $1.3\text{--}4.8\times$ speedup over V1 by streaming scattered KV blocks directly into shared memory without materializing an intermediate execution buffer, fusing different types of attention into a single pass, and reusing centroid scores. As cache miss ratios increase toward $50\text{--}100\%$, PCIe transfers increasingly dominate latency for both systems, reducing the relative benefits of lower HBM traffic and kernel fusion. Nevertheless, even at $100\%$ misses, V2 remains $1.2\text{--}2.2\times$ faster than V1 by eliminating GPU-side gather copies and redundant kernel launches.

Table~\ref{tab:fused} also shows that V2's relative speedup over V1 grows with context length. We attribute this trend to two main reasons. First, at short contexts ($30\text{K}$), fixed per-kernel overheads, including kernel launches and split-merge reductions, account for a larger fraction of the total runtime, limiting the achievable speedup. Second, at $30\text{K}$, V1's temporary Execution Buffer still fits largely inside A100's $40\,\text{MB}$ L2 cache, mitigating the cost of redundant gather copies. At $1\text{M}$, these intermediate buffers far exceed L2 capacity and spill into HBM, amplifying the overhead of redundant HBM traffic and centroid recomputation in V1. By directly streaming scattered blocks and reusing TopK scores, V2 avoids these costs and realizes greater bandwidth savings.

\subsubsection{End-to-End Decoding Latency and Throughput}
\label{subsec:eval-e2e}

We evaluate end-to-end decoding latency (TPOT) and throughput of the three methods to assess the combined benefits of V2's optimizations. Table~\ref{tab:e2e} compares them on Llama3-8B-1048K using the NIAH dataset across $30\text{K}\text{--}1\text{M}$ contexts and varying batch sizes. Compared with Full FlashAttention, V2 reduces decoding latency by $13.4\text{--}59.9\%$ while scaling far beyond GPU memory limits to larger batch sizes and $1\text{M}$ context. Notably, at small batch sizes (e.g., $B=1$ at $30\text{K}$ and $120\text{K}$), V1 is slower than Full FlashAttention because dense GPU attention finishes quickly on small KV sizes, whereas V1's implementation incurs fixed host round-trips, CPU thread-pool synchronization, and extra gather copies that outweigh HBM savings from sparse attention.

\begin{table}[h]
  \centering\footnotesize
  \caption{End-to-end decoding latency (TPOT) and throughput on Llama3-8B-1048K (NIAH). ``vs.\ Full'' and ``vs.\ V1'' report V2's decoding latency reduction. V2 consistently outperforms all baselines across different contexts and batch sizes.}
  \label{tab:e2e}
  \setlength{\tabcolsep}{2.8pt}
  \begin{tabular}{@{}l c ll c ll c llll}
    \toprule
    \multirow{2}{*}[-2pt]{Batch size / Context len} & & \multicolumn{2}{c}{Full FlashAttention} & & \multicolumn{2}{c}{V1} & & \multicolumn{4}{c}{V2}\\
    \cmidrule(lr){3-4}\cmidrule(lr){6-7}\cmidrule(l){9-12}
    & & ms/step\,$\downarrow$ & tokens/s\,$\uparrow$ & & ms/step\,$\downarrow$ & tokens/s\,$\uparrow$ & & ms/step\,$\downarrow$ & tokens/s\,$\uparrow$ & \textit{vs.\ Full} & \textit{vs.\ V1}\\
    \midrule
    B1 / 30K & & 16.64 & 60.10 & & 26.54 & 37.68 & & 14.41 & 69.40 & \cellcolor{speedBlue!9}\textit{13.40\%} & \cellcolor{speedBlue!32}\textit{45.70\%}\\
    B2 / 30K & & 18.03 & 110.93 & & 27.09 & 73.83 & & 14.66 & 136.43 & \cellcolor{speedBlue!13}\textit{18.69\%} & \cellcolor{speedBlue!32}\textit{45.88\%}\\
    B4 / 30K & & 22.79 & 175.52 & & 27.80 & 143.88 & & 15.26 & 262.12 & \cellcolor{speedBlue!23}\textit{33.04\%} & \cellcolor{speedBlue!32}\textit{45.11\%}\\
    B8 / 30K & & 32.45 & 246.53 & & 28.03 & 285.41 & & 16.55 & 483.38 & \cellcolor{speedBlue!34}\textit{49.00\%} & \cellcolor{speedBlue!29}\textit{40.96\%}\\
    B16 / 30K & & 51.08 & 313.23 & & 31.56 & 506.97 & & 20.50 & 780.49 & \cellcolor{speedBlue!42}\textit{59.87\%} & \cellcolor{speedBlue!25}\textit{35.04\%}\\
    B32 / 30K & & \multicolumn{2}{c}{\textit{OOM}} & & 39.14 & 817.58 & & 26.93 & 1188.27 & -- & \cellcolor{speedBlue!22}\textit{31.20\%}\\
    B64 / 30K & & \multicolumn{2}{c}{\textit{OOM}} & & 57.38 & 1115.37 & & 40.20 & 1592.04 & -- & \cellcolor{speedBlue!21}\textit{29.94\%}\\
    \midrule
    B1 / 120K & & 23.41 & 42.72 & & 27.75 & 36.04 & & 16.28 & 61.43 & \cellcolor{speedBlue!21}\textit{30.46\%} & \cellcolor{speedBlue!29}\textit{41.33\%}\\
    B2 / 120K & & 32.44 & 61.65 & & 29.00 & 68.97 & & 17.27 & 115.81 & \cellcolor{speedBlue!33}\textit{46.76\%} & \cellcolor{speedBlue!28}\textit{40.45\%}\\
    B4 / 120K & & 51.15 & 78.20 & & 32.58 & 122.77 & & 20.75 & 192.77 & \cellcolor{speedBlue!42}\textit{59.43\%} & \cellcolor{speedBlue!25}\textit{36.31\%}\\
    B8 / 120K & & \multicolumn{2}{c}{\textit{OOM}} & & 38.61 & 207.20 & & 25.31 & 316.08 & -- & \cellcolor{speedBlue!24}\textit{34.45\%}\\
    B16 / 120K & & \multicolumn{2}{c}{\textit{OOM}} & & 52.12 & 306.98 & & 35.23 & 454.16 & -- & \cellcolor{speedBlue!23}\textit{32.41\%}\\
    \midrule
    B1 / 1M & & \multicolumn{2}{c}{\textit{OOM}} & & 68.98 & 14.50 & & 33.66 & 29.71 & -- & \cellcolor{speedBlue!36}\textit{51.20\%}\\
    B2 / 1M & & \multicolumn{2}{c}{\textit{OOM}} & & 94.34 & 21.20 & & 45.57 & 43.89 & -- & \cellcolor{speedBlue!36}\textit{51.70\%}\\
    \bottomrule
  \end{tabular}
\end{table}

In contrast, \method{} consistently outperforms both baselines from $B=1$, cutting latency over V1 by $29.9\text{--}45.9\%$ at $30\text{K}$, $32.4\text{--}41.3\%$ at $120\text{K}$, and up to $51.7\%$ at $1\text{M}$. These gains stem from different optimizations across workload regimes. At small batch sizes, GPU-side CLOCK management eliminates host synchronization and enables full-path CUDA Graph capture, while adaptive KV offloading avoids PCIe transfers when the KV cache fits in GPU memory. At larger batch sizes, where V1's CPU overhead is largely masked, V2 still sustains $30\%\text{--}35\%$ lower latency by eliminating redundant HBM access with fused sparse attention. At $1\text{M}$ context, both bottlenecks intensify in V1: CPU cache management scales poorly with cluster number, and oversized intermediate buffers spill beyond L2 into HBM. By addressing both bottlenecks, V2 reduces decoding latency by over $51\%$.

\begin{figure}[!htb]
  \centering
  \includegraphics[width=.9\linewidth]{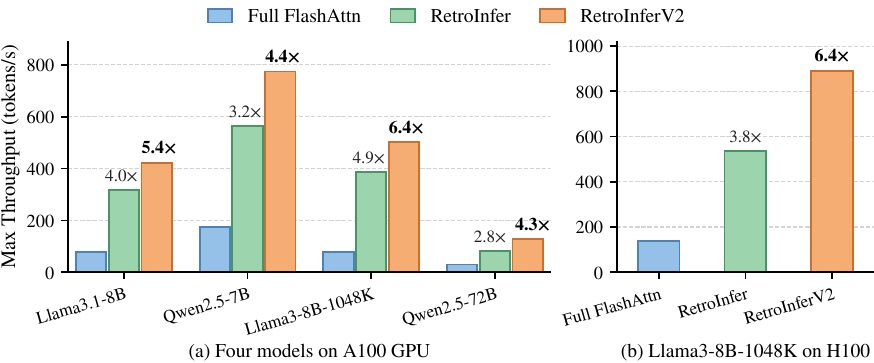}
  \caption{Maximum decoding throughput at $120\text{K}$ NIAH context across (a) four models on A100 GPU (8$\times$A100 for Qwen2.5-72B) and (b) Llama3-8B-1048K on one H100 GPU. Bar labels denote speedups over Full FlashAttention; \method{} achieves the highest throughput across all settings.}
  \label{fig:e2e-max-tp}
\end{figure}

Figure~\ref{fig:e2e-max-tp}(a) shows the peak decoding throughput across four models on A100 at a $120\text{K}$ NIAH context. \method{} achieves $4.3\text{--}6.4\times$ the throughput of Full FlashAttention and $30.1\text{--}56.6\%$ higher throughput than V1, demonstrating strong generality across model sizes, architectures and multi-GPU configurations. Figure~\ref{fig:e2e-max-tp}(b) evaluates Llama3-8B-1048K on H100 at the same context. \method{} reaches $6.4\times$ the peak throughput of Full FlashAttention and $67\%$ higher throughput than V1, further demonstrating its generality across GPU architectures.

\begin{figure}[!htb]
  \centering
  \includegraphics[width=.9\linewidth]{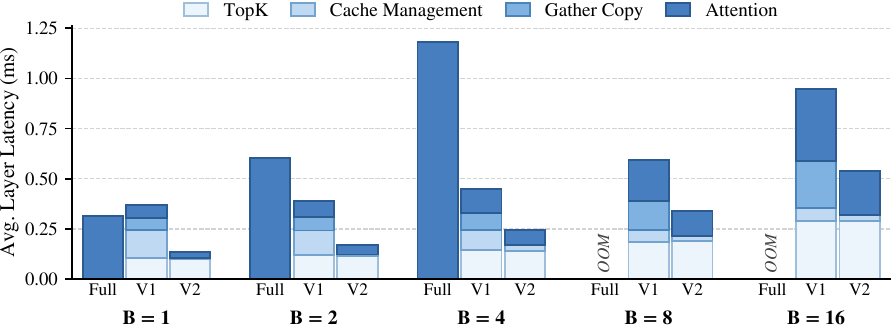}
  \caption{Per-layer attention-module latency breakdown on Llama3-8B-1048K (NIAH, $120\text{K}$). V2 replaces V1's CPU caching with GPU CLOCK management, eliminates Gather Copy and fuses attention, and thus substantially reduces per-layer latency.}
  \label{fig:e2e-breakdown}
\end{figure}

Figure~\ref{fig:e2e-breakdown} decomposes per-layer attention-module latency at $120\text{K}$ context across different batch sizes, illustrating the contribution of each optimization in \method{}. At small batch sizes ($B=1$), V1's CPU LRU lookup and update cannot be hidden behind short GPU attention kernels, consuming $37.9\%$ of layer time; together with Gather Copy ($16.6\%$), these overheads make V1 $17.5\%$ slower than Full FlashAttention. By replacing CPU caching with GPU CLOCK and fusing attention, V2 eliminates these stalls and cuts per-layer latency by $63.7\%$ over V1 and $57.3\%$ over Full FlashAttention. 

As the batch size increases to $B=16$, heavier GPU estimation and main attention progressively overlap with V1's CPU lookup and asynchronous LRU updates, thereby leaving only D2H transfers on the critical path and reducing V1's exposed Cache Management share from $37.9\%$ down to $6.7\%$. In this heavy-workload scenario, V1's bottleneck shifts to redundant Gather Copy ($25.0\%$) and unfused two-pass Attention ($37.8\%$). By removing Gather Copy and fusing all three zones into a single attention kernel, V2 sustains a $42.9\%$ per-layer latency reduction over V1 at $B=16$. Moreover, its GPU-side cache management overhead remains small, accounting for only $5.5\%$ of layer time even under high concurrency.

\section{Conclusion}
\label{sec:conclusion}

We presented \method{}, an enhanced training-free sparse attention engine that advances both the estimation accuracy and decoding efficiency of RetroInfer. Building on RetroInfer's cluster-based index and heterogeneous CPU--GPU memory layout, \method{} co-designs algorithmic and system-level improvements across the execution pipeline. On the algorithmic side, \emph{second-order attention estimation} augments the Meta Index with diagonal cluster variance derived from the Taylor expansion, narrowing the residual underestimation of V1's first-order estimation. On the system side, \emph{GPU-centric fused execution} moves cache control to GPU via a parallel CLOCK kernel to eliminate host round-trips and enable full-path CUDA Graph capture, while unifying exact and estimated attention in a single fused sparse attention kernel that streams scattered KV blocks directly without intermediate HBM reads and writes. Extensive evaluations show that \method{} consistently improves long-context task accuracy over RetroInfer while delivering up to $67\%$ higher peak decoding throughput than RetroInfer, and up to $6.4\times$ over full attention.

\bibliographystyle{unsrtnat}
\bibliography{ref}

\clearpage
\appendix
\section{Extended Cache Management Results}
\label{app:cache}

Table~\ref{tab:app-cache} extends the evaluation of the GPU CLOCK kernel (\S\ref{subsec:eval-cache}) across three models (Llama3.1-8B, Llama3-8B-1048K, and Qwen2.5-7B), three cache sizes ($5\%$, $10\%$, and $20\%$), and additional datasets (\texttt{fwe}, \texttt{vt}, and \texttt{qa1}). Llama3.1-8B and Qwen2.5-7B are evaluated up to $120\text{K}$ context since their maximum supported context window is $128\text{K}$. The results follow the same trends as the main evaluation with nearly identical miss ratios between V2's GPU CLOCK and V1's CPU LRU. V2 achieves $2.9(4.9)\text{--}7.2(15.1)\times$ speedup on Llama3.1-8B, $1.6(5.0)\text{--}7.3(15.7)\times$ on Llama3-8B-1048K, and $3.2(5.2)\text{--}6.7(11.5)\times$ on Qwen2.5-7B across different workloads, demonstrating strong generality across models and datasets. 

Moreover, as the cache size increases from $5\%$ to $20\%$, V2's speedup over V1 widens further due to reduced miss ratios. Fewer cache misses directly translate into fewer CLOCK evictions and block allocations in V2, whereas V1's overhead of D2H transfers and CPU thread-pool synchronization remains largely unchanged and the cost of sequential checking and maintaining cache blocks increases with cache size on the CPU side.

{\footnotesize
\setlength{\tabcolsep}{4.5pt}
\setlength{\LTcapwidth}{\textwidth}
\renewcommand{\arraystretch}{1.02}
\begin{longtable}{@{}l c ccc cc@{}}
  \caption{Per-layer cache management latency ($\mu$s) and block miss ratio (\%) across different models, cache sizes, datasets, context lengths, and batch sizes. V1 reports synchronous D2H transfer plus CPU lookup latency with asynchronous LRU update latency in parentheses; Speedup reports V2's gain over V1's lookup-only latency and total latency (in parentheses). V2 consistently outperforms V1 across all workloads with nearly identical miss ratios.}
  \label{tab:app-cache}\\
  \toprule
  \multirow{2}{*}[-2pt]{Dataset / Context len} & \multirow{2}{*}[-2pt]{Batch size} & \multicolumn{3}{c}{Latency ($\mu$s)} & \multicolumn{2}{c}{Block Miss Ratio (\%)}\\
  \cmidrule(lr){3-5}\cmidrule(l){6-7}
  & & V1 (CPU) & V2 (GPU) & \textit{Speedup} & V1 (LRU) & V2 (CLOCK)\\
  \midrule
  \endfirsthead
  \caption[]{Per-layer cache management latency ($\mu$s) and block miss ratio (\%) (continued).}\\
  \toprule
  \multirow{2}{*}[-2pt]{Dataset / Context len} & \multirow{2}{*}[-2pt]{Batch size} & \multicolumn{3}{c}{Latency ($\mu$s)} & \multicolumn{2}{c}{Block Miss Ratio (\%)}\\
  \cmidrule(lr){3-5}\cmidrule(l){6-7}
  & & V1 (CPU) & V2 (GPU) & \textit{Speedup} & V1 (LRU) & V2 (CLOCK)\\
  \midrule
  \endhead
  \midrule
  \multicolumn{7}{r}{\textit{Continued on next page}}\\
  \endfoot
  \bottomrule
  \endlastfoot
  \multicolumn{7}{@{}c}{\textbf{Llama3.1-8B, Cache Size = 5\%}}\\*
  \midrule
  \multirow{3}{*}{NIAH / 30K} & 1 & \makebox[2.45em][r]{121.6}\,\makebox[4.15em][l]{(+71.3)} & 21.5 & \cellcolor{speedBlue!35}\makebox[2.45em][r]{\textit{5.66$\times$}}\,\makebox[3.55em][l]{\textit{(8.97$\times$)}} & 9.95 & 10.99\\*
  & 4 & \makebox[2.45em][r]{124.4}\,\makebox[4.15em][l]{(+70.6)} & 23.2 & \cellcolor{speedBlue!33}\makebox[2.45em][r]{\textit{5.36$\times$}}\,\makebox[3.55em][l]{\textit{(8.40$\times$)}} & 9.95 & 10.98\\*
  & 16 & \makebox[2.45em][r]{124.5}\,\makebox[4.15em][l]{(+116.4)} & 23.6 & \cellcolor{speedBlue!33}\makebox[2.45em][r]{\textit{5.29$\times$}}\,\makebox[3.55em][l]{\textit{(10.23$\times$)}} & 9.95 & 10.98\\
  \arrayrulecolor{black!25}\specialrule{0.3pt}{1pt}{1pt}\arrayrulecolor{black}
  \multirow{3}{*}{NIAH / 120K} & 1 & \makebox[2.45em][r]{120.9}\,\makebox[4.15em][l]{(+71.5)} & 37.5 & \cellcolor{speedBlue!17}\makebox[2.45em][r]{\textit{3.22$\times$}}\,\makebox[3.55em][l]{\textit{(5.13$\times$)}} & 10.97 & 11.66\\*
  & 4 & \makebox[2.45em][r]{124.7}\,\makebox[4.15em][l]{(+122.0)} & 40.6 & \cellcolor{speedBlue!16}\makebox[2.45em][r]{\textit{3.07$\times$}}\,\makebox[3.55em][l]{\textit{(6.07$\times$)}} & 10.97 & 11.66\\*
  & 16 & \makebox[2.45em][r]{181.9}\,\makebox[4.15em][l]{(+285.6)} & 49.8 & \cellcolor{speedBlue!20}\makebox[2.45em][r]{\textit{3.65$\times$}}\,\makebox[3.55em][l]{\textit{(9.38$\times$)}} & 10.97 & 11.65\\
  \arrayrulecolor{black!25}\specialrule{0.3pt}{1pt}{1pt}\arrayrulecolor{black}
  \multirow{3}{*}{fwe / 120K} & 1 & \makebox[2.45em][r]{121.8}\,\makebox[4.15em][l]{(+71.6)} & 38.9 & \cellcolor{speedBlue!16}\makebox[2.45em][r]{\textit{3.13$\times$}}\,\makebox[3.55em][l]{\textit{(4.97$\times$)}} & 11.02 & 11.80\\*
  & 4 & \makebox[2.45em][r]{131.3}\,\makebox[4.15em][l]{(+123.0)} & 41.6 & \cellcolor{speedBlue!16}\makebox[2.45em][r]{\textit{3.15$\times$}}\,\makebox[3.55em][l]{\textit{(6.11$\times$)}} & 11.02 & 11.80\\*
  & 16 & \makebox[2.45em][r]{179.5}\,\makebox[4.15em][l]{(+282.9)} & 51.5 & \cellcolor{speedBlue!19}\makebox[2.45em][r]{\textit{3.48$\times$}}\,\makebox[3.55em][l]{\textit{(8.97$\times$)}} & 11.02 & 11.79\\
  \arrayrulecolor{black!25}\specialrule{0.3pt}{1pt}{1pt}\arrayrulecolor{black}
  \multirow{3}{*}{vt / 120K} & 1 & \makebox[2.45em][r]{122.1}\,\makebox[4.15em][l]{(+71.7)} & 39.9 & \cellcolor{speedBlue!16}\makebox[2.45em][r]{\textit{3.06$\times$}}\,\makebox[3.55em][l]{\textit{(4.85$\times$)}} & 11.85 & 12.86\\*
  & 4 & \makebox[2.45em][r]{124.6}\,\makebox[4.15em][l]{(+122.8)} & 43.0 & \cellcolor{speedBlue!14}\makebox[2.45em][r]{\textit{2.90$\times$}}\,\makebox[3.55em][l]{\textit{(5.75$\times$)}} & 11.85 & 12.86\\*
  & 16 & \makebox[2.45em][r]{180.5}\,\makebox[4.15em][l]{(+281.7)} & 52.2 & \cellcolor{speedBlue!19}\makebox[2.45em][r]{\textit{3.46$\times$}}\,\makebox[3.55em][l]{\textit{(8.85$\times$)}} & 11.85 & 12.85\\
  \arrayrulecolor{black!25}\specialrule{0.3pt}{1pt}{1pt}\arrayrulecolor{black}
  \multirow{3}{*}{qa1 / 120K} & 1 & \makebox[2.45em][r]{121.2}\,\makebox[4.15em][l]{(+72.0)} & 37.9 & \cellcolor{speedBlue!17}\makebox[2.45em][r]{\textit{3.20$\times$}}\,\makebox[3.55em][l]{\textit{(5.10$\times$)}} & 12.60 & 13.34\\*
  & 4 & \makebox[2.45em][r]{124.7}\,\makebox[4.15em][l]{(+128.3)} & 41.0 & \cellcolor{speedBlue!16}\makebox[2.45em][r]{\textit{3.05$\times$}}\,\makebox[3.55em][l]{\textit{(6.18$\times$)}} & 12.60 & 13.33\\*
  & 16 & \makebox[2.45em][r]{175.1}\,\makebox[4.15em][l]{(+291.1)} & 51.2 & \cellcolor{speedBlue!18}\makebox[2.45em][r]{\textit{3.42$\times$}}\,\makebox[3.55em][l]{\textit{(9.11$\times$)}} & 12.60 & 13.33\\
  \midrule
  \multicolumn{7}{@{}c}{\textbf{Llama3.1-8B, Cache Size = 10\%}}\\*
  \midrule
  \multirow{3}{*}{NIAH / 30K} & 1 & \makebox[2.45em][r]{121.6}\,\makebox[4.15em][l]{(+71.3)} & 18.4 & \cellcolor{speedBlue!40}\makebox[2.45em][r]{\textit{6.60$\times$}}\,\makebox[3.55em][l]{\textit{(10.48$\times$)}} & 6.14 & 6.64\\*
  & 4 & \makebox[2.45em][r]{123.8}\,\makebox[4.15em][l]{(+70.1)} & 19.1 & \cellcolor{speedBlue!40}\makebox[2.45em][r]{\textit{6.48$\times$}}\,\makebox[3.55em][l]{\textit{(10.15$\times$)}} & 6.14 & 6.64\\*
  & 16 & \makebox[2.45em][r]{125.7}\,\makebox[4.15em][l]{(+107.7)} & 20.1 & \cellcolor{speedBlue!39}\makebox[2.45em][r]{\textit{6.24$\times$}}\,\makebox[3.55em][l]{\textit{(11.59$\times$)}} & 6.14 & 6.64\\
  \arrayrulecolor{black!25}\specialrule{0.3pt}{1pt}{1pt}\arrayrulecolor{black}
  \multirow{3}{*}{NIAH / 120K} & 1 & \makebox[2.45em][r]{121.5}\,\makebox[4.15em][l]{(+70.7)} & 27.3 & \cellcolor{speedBlue!26}\makebox[2.45em][r]{\textit{4.45$\times$}}\,\makebox[3.55em][l]{\textit{(7.04$\times$)}} & 6.58 & 6.87\\*
  & 4 & \makebox[2.45em][r]{147.3}\,\makebox[4.15em][l]{(+110.8)} & 29.4 & \cellcolor{speedBlue!31}\makebox[2.45em][r]{\textit{5.02$\times$}}\,\makebox[3.55em][l]{\textit{(8.80$\times$)}} & 6.58 & 6.87\\*
  & 16 & \makebox[2.45em][r]{180.7}\,\makebox[4.15em][l]{(+254.5)} & 31.4 & \cellcolor{speedBlue!36}\makebox[2.45em][r]{\textit{5.75$\times$}}\,\makebox[3.55em][l]{\textit{(13.86$\times$)}} & 6.58 & 6.87\\
  \arrayrulecolor{black!25}\specialrule{0.3pt}{1pt}{1pt}\arrayrulecolor{black}
  \multirow{3}{*}{fwe / 120K} & 1 & \makebox[2.45em][r]{121.9}\,\makebox[4.15em][l]{(+70.9)} & 26.6 & \cellcolor{speedBlue!27}\makebox[2.45em][r]{\textit{4.58$\times$}}\,\makebox[3.55em][l]{\textit{(7.24$\times$)}} & 6.18 & 6.58\\*
  & 4 & \makebox[2.45em][r]{126.7}\,\makebox[4.15em][l]{(+106.8)} & 28.3 & \cellcolor{speedBlue!26}\makebox[2.45em][r]{\textit{4.47$\times$}}\,\makebox[3.55em][l]{\textit{(8.24$\times$)}} & 6.18 & 6.57\\*
  & 16 & \makebox[2.45em][r]{178.7}\,\makebox[4.15em][l]{(+251.5)} & 30.7 & \cellcolor{speedBlue!37}\makebox[2.45em][r]{\textit{5.82$\times$}}\,\makebox[3.55em][l]{\textit{(14.00$\times$)}} & 6.18 & 6.56\\
  \arrayrulecolor{black!25}\specialrule{0.3pt}{1pt}{1pt}\arrayrulecolor{black}
  \multirow{3}{*}{vt / 120K} & 1 & \makebox[2.45em][r]{122.2}\,\makebox[4.15em][l]{(+71.0)} & 27.6 & \cellcolor{speedBlue!26}\makebox[2.45em][r]{\textit{4.42$\times$}}\,\makebox[3.55em][l]{\textit{(6.98$\times$)}} & 7.43 & 7.89\\*
  & 4 & \makebox[2.45em][r]{125.7}\,\makebox[4.15em][l]{(+112.2)} & 29.7 & \cellcolor{speedBlue!25}\makebox[2.45em][r]{\textit{4.23$\times$}}\,\makebox[3.55em][l]{\textit{(8.01$\times$)}} & 7.43 & 7.89\\*
  & 16 & \makebox[2.45em][r]{178.4}\,\makebox[4.15em][l]{(+250.4)} & 31.7 & \cellcolor{speedBlue!35}\makebox[2.45em][r]{\textit{5.62$\times$}}\,\makebox[3.55em][l]{\textit{(13.51$\times$)}} & 7.43 & 7.88\\
  \arrayrulecolor{black!25}\specialrule{0.3pt}{1pt}{1pt}\arrayrulecolor{black}
  \multirow{3}{*}{qa1 / 120K} & 1 & \makebox[2.45em][r]{120.6}\,\makebox[4.15em][l]{(+70.6)} & 28.7 & \cellcolor{speedBlue!24}\makebox[2.45em][r]{\textit{4.21$\times$}}\,\makebox[3.55em][l]{\textit{(6.67$\times$)}} & 7.11 & 7.49\\*
  & 4 & \makebox[2.45em][r]{125.0}\,\makebox[4.15em][l]{(+113.4)} & 29.7 & \cellcolor{speedBlue!24}\makebox[2.45em][r]{\textit{4.21$\times$}}\,\makebox[3.55em][l]{\textit{(8.03$\times$)}} & 7.11 & 7.48\\*
  & 16 & \makebox[2.45em][r]{176.1}\,\makebox[4.15em][l]{(+254.0)} & 32.8 & \cellcolor{speedBlue!33}\makebox[2.45em][r]{\textit{5.37$\times$}}\,\makebox[3.55em][l]{\textit{(13.12$\times$)}} & 7.11 & 7.48\\
  \pagebreak
  \multicolumn{7}{@{}c}{\textbf{Llama3.1-8B, Cache Size = 20\%}}\\*
  \midrule
  \multirow{3}{*}{NIAH / 30K} & 1 & \makebox[2.45em][r]{122.3}\,\makebox[4.15em][l]{(+71.5)} & 17.4 & \cellcolor{speedBlue!42}\makebox[2.45em][r]{\textit{7.02$\times$}}\,\makebox[3.55em][l]{\textit{(11.14$\times$)}} & 4.98 & 5.07\\*
  & 4 & \makebox[2.45em][r]{123.9}\,\makebox[4.15em][l]{(+70.4)} & 17.4 & \cellcolor{speedBlue!42}\makebox[2.45em][r]{\textit{7.11$\times$}}\,\makebox[3.55em][l]{\textit{(11.16$\times$)}} & 4.98 & 5.06\\*
  & 16 & \makebox[2.45em][r]{125.2}\,\makebox[4.15em][l]{(+104.1)} & 17.4 & \cellcolor{speedBlue!43}\makebox[2.45em][r]{\textit{7.19$\times$}}\,\makebox[3.55em][l]{\textit{(13.18$\times$)}} & 4.98 & 5.07\\
  \arrayrulecolor{black!25}\specialrule{0.3pt}{1pt}{1pt}\arrayrulecolor{black}
  \multirow{3}{*}{NIAH / 120K} & 1 & \makebox[2.45em][r]{120.8}\,\makebox[4.15em][l]{(+70.1)} & 25.3 & \cellcolor{speedBlue!29}\makebox[2.45em][r]{\textit{4.78$\times$}}\,\makebox[3.55em][l]{\textit{(7.56$\times$)}} & 5.64 & 5.70\\*
  & 4 & \makebox[2.45em][r]{125.2}\,\makebox[4.15em][l]{(+105.9)} & 26.3 & \cellcolor{speedBlue!29}\makebox[2.45em][r]{\textit{4.76$\times$}}\,\makebox[3.55em][l]{\textit{(8.79$\times$)}} & 5.64 & 5.70\\*
  & 16 & \makebox[2.45em][r]{179.3}\,\makebox[4.15em][l]{(+241.7)} & 28.3 & \cellcolor{speedBlue!39}\makebox[2.45em][r]{\textit{6.33$\times$}}\,\makebox[3.55em][l]{\textit{(14.86$\times$)}} & 5.64 & 5.70\\
  \arrayrulecolor{black!25}\specialrule{0.3pt}{1pt}{1pt}\arrayrulecolor{black}
  \multirow{3}{*}{fwe / 120K} & 1 & \makebox[2.45em][r]{120.4}\,\makebox[4.15em][l]{(+70.4)} & 25.3 & \cellcolor{speedBlue!29}\makebox[2.45em][r]{\textit{4.77$\times$}}\,\makebox[3.55em][l]{\textit{(7.55$\times$)}} & 5.09 & 5.16\\*
  & 4 & \makebox[2.45em][r]{122.6}\,\makebox[4.15em][l]{(+105.8)} & 25.6 & \cellcolor{speedBlue!29}\makebox[2.45em][r]{\textit{4.79$\times$}}\,\makebox[3.55em][l]{\textit{(8.92$\times$)}} & 5.09 & 5.16\\*
  & 16 & \makebox[2.45em][r]{176.6}\,\makebox[4.15em][l]{(+239.6)} & 27.6 & \cellcolor{speedBlue!40}\makebox[2.45em][r]{\textit{6.39$\times$}}\,\makebox[3.55em][l]{\textit{(15.06$\times$)}} & 5.09 & 5.15\\
  \arrayrulecolor{black!25}\specialrule{0.3pt}{1pt}{1pt}\arrayrulecolor{black}
  \multirow{3}{*}{vt / 120K} & 1 & \makebox[2.45em][r]{121.8}\,\makebox[4.15em][l]{(+70.3)} & 25.6 & \cellcolor{speedBlue!29}\makebox[2.45em][r]{\textit{4.76$\times$}}\,\makebox[3.55em][l]{\textit{(7.50$\times$)}} & 5.99 & 6.09\\*
  & 4 & \makebox[2.45em][r]{125.2}\,\makebox[4.15em][l]{(+103.6)} & 26.6 & \cellcolor{speedBlue!28}\makebox[2.45em][r]{\textit{4.70$\times$}}\,\makebox[3.55em][l]{\textit{(8.60$\times$)}} & 5.99 & 6.09\\*
  & 16 & \makebox[2.45em][r]{175.3}\,\makebox[4.15em][l]{(+239.5)} & 28.7 & \cellcolor{speedBlue!38}\makebox[2.45em][r]{\textit{6.12$\times$}}\,\makebox[3.55em][l]{\textit{(14.47$\times$)}} & 5.99 & 6.09\\
  \arrayrulecolor{black!25}\specialrule{0.3pt}{1pt}{1pt}\arrayrulecolor{black}
  \multirow{3}{*}{qa1 / 120K} & 1 & \makebox[2.45em][r]{121.5}\,\makebox[4.15em][l]{(+69.9)} & 25.6 & \cellcolor{speedBlue!28}\makebox[2.45em][r]{\textit{4.75$\times$}}\,\makebox[3.55em][l]{\textit{(7.48$\times$)}} & 5.27 & 5.35\\*
  & 4 & \makebox[2.45em][r]{125.5}\,\makebox[4.15em][l]{(+105.2)} & 26.6 & \cellcolor{speedBlue!28}\makebox[2.45em][r]{\textit{4.71$\times$}}\,\makebox[3.55em][l]{\textit{(8.67$\times$)}} & 5.27 & 5.35\\*
  & 16 & \makebox[2.45em][r]{176.3}\,\makebox[4.15em][l]{(+240.1)} & 28.7 & \cellcolor{speedBlue!39}\makebox[2.45em][r]{\textit{6.15$\times$}}\,\makebox[3.55em][l]{\textit{(14.52$\times$)}} & 5.27 & 5.35\\
  \midrule
  \multicolumn{7}{@{}c}{\textbf{Llama3-8B-1048K, Cache Size = 5\%}}\\*
  \midrule
  \multirow{3}{*}{NIAH / 30K} & 1 & \makebox[2.45em][r]{121.8}\,\makebox[4.15em][l]{(+71.2)} & 19.5 & \cellcolor{speedBlue!39}\makebox[2.45em][r]{\textit{6.26$\times$}}\,\makebox[3.55em][l]{\textit{(9.90$\times$)}} & 5.22 & 5.73\\*
  & 4 & \makebox[2.45em][r]{124.9}\,\makebox[4.15em][l]{(+70.8)} & 21.2 & \cellcolor{speedBlue!37}\makebox[2.45em][r]{\textit{5.90$\times$}}\,\makebox[3.55em][l]{\textit{(9.25$\times$)}} & 5.22 & 5.72\\*
  & 16 & \makebox[2.45em][r]{125.3}\,\makebox[4.15em][l]{(+105.8)} & 21.5 & \cellcolor{speedBlue!37}\makebox[2.45em][r]{\textit{5.83$\times$}}\,\makebox[3.55em][l]{\textit{(10.75$\times$)}} & 5.22 & 5.73\\
  \arrayrulecolor{black!25}\specialrule{0.3pt}{1pt}{1pt}\arrayrulecolor{black}
  \multirow{3}{*}{NIAH / 120K} & 1 & \makebox[2.45em][r]{122.8}\,\makebox[4.15em][l]{(+70.7)} & 29.7 & \cellcolor{speedBlue!24}\makebox[2.45em][r]{\textit{4.13$\times$}}\,\makebox[3.55em][l]{\textit{(6.51$\times$)}} & 4.77 & 4.91\\*
  & 4 & \makebox[2.45em][r]{124.8}\,\makebox[4.15em][l]{(+108.4)} & 31.4 & \cellcolor{speedBlue!23}\makebox[2.45em][r]{\textit{3.97$\times$}}\,\makebox[3.55em][l]{\textit{(7.43$\times$)}} & 4.77 & 4.91\\*
  & 16 & \makebox[2.45em][r]{179.4}\,\makebox[4.15em][l]{(+252.2)} & 36.2 & \cellcolor{speedBlue!30}\makebox[2.45em][r]{\textit{4.96$\times$}}\,\makebox[3.55em][l]{\textit{(11.93$\times$)}} & 4.77 & 4.91\\
  \arrayrulecolor{black!25}\specialrule{0.3pt}{1pt}{1pt}\arrayrulecolor{black}
  \multirow{3}{*}{NIAH / 1M} & 1 & \makebox[2.45em][r]{156.4}\,\makebox[4.15em][l]{(+331.1)} & 97.3 & \cellcolor{speedBlue!5}\makebox[2.45em][r]{\textit{1.61$\times$}}\,\makebox[3.55em][l]{\textit{(5.01$\times$)}} & 8.15 & 8.47\\*
  & 4 & \makebox[2.45em][r]{270.4}\,\makebox[4.15em][l]{(+607.6)} & 116.7 & \cellcolor{speedBlue!10}\makebox[2.45em][r]{\textit{2.32$\times$}}\,\makebox[3.55em][l]{\textit{(7.52$\times$)}} & 8.15 & 8.48\\*
  & 16 & \makebox[2.45em][r]{715.9}\,\makebox[4.15em][l]{(+1716.9)} & 216.1 & \cellcolor{speedBlue!18}\makebox[2.45em][r]{\textit{3.31$\times$}}\,\makebox[3.55em][l]{\textit{(11.26$\times$)}} & 8.15 & 8.42\\
  \arrayrulecolor{black!25}\specialrule{0.3pt}{1pt}{1pt}\arrayrulecolor{black}
  \multirow{3}{*}{fwe / 120K} & 1 & \makebox[2.45em][r]{121.8}\,\makebox[4.15em][l]{(+70.9)} & 31.4 & \cellcolor{speedBlue!22}\makebox[2.45em][r]{\textit{3.88$\times$}}\,\makebox[3.55em][l]{\textit{(6.14$\times$)}} & 7.28 & 7.54\\*
  & 4 & \makebox[2.45em][r]{127.5}\,\makebox[4.15em][l]{(+112.4)} & 33.5 & \cellcolor{speedBlue!21}\makebox[2.45em][r]{\textit{3.81$\times$}}\,\makebox[3.55em][l]{\textit{(7.17$\times$)}} & 7.28 & 7.55\\*
  & 16 & \makebox[2.45em][r]{177.8}\,\makebox[4.15em][l]{(+258.0)} & 39.6 & \cellcolor{speedBlue!27}\makebox[2.45em][r]{\textit{4.49$\times$}}\,\makebox[3.55em][l]{\textit{(11.01$\times$)}} & 7.28 & 7.54\\
  \arrayrulecolor{black!25}\specialrule{0.3pt}{1pt}{1pt}\arrayrulecolor{black}
  \multirow{3}{*}{vt / 120K} & 1 & \makebox[2.45em][r]{121.3}\,\makebox[4.15em][l]{(+71.8)} & 36.5 & \cellcolor{speedBlue!18}\makebox[2.45em][r]{\textit{3.32$\times$}}\,\makebox[3.55em][l]{\textit{(5.29$\times$)}} & 12.49 & 13.20\\*
  & 4 & \makebox[2.45em][r]{125.3}\,\makebox[4.15em][l]{(+127.5)} & 38.6 & \cellcolor{speedBlue!17}\makebox[2.45em][r]{\textit{3.25$\times$}}\,\makebox[3.55em][l]{\textit{(6.55$\times$)}} & 12.49 & 13.21\\*
  & 16 & \makebox[2.45em][r]{177.5}\,\makebox[4.15em][l]{(+290.3)} & 47.8 & \cellcolor{speedBlue!21}\makebox[2.45em][r]{\textit{3.71$\times$}}\,\makebox[3.55em][l]{\textit{(9.79$\times$)}} & 12.49 & 13.20\\
  \arrayrulecolor{black!25}\specialrule{0.3pt}{1pt}{1pt}\arrayrulecolor{black}
  \multirow{3}{*}{qa1 / 120K} & 1 & \makebox[2.45em][r]{122.1}\,\makebox[4.15em][l]{(+70.6)} & 29.4 & \cellcolor{speedBlue!24}\makebox[2.45em][r]{\textit{4.16$\times$}}\,\makebox[3.55em][l]{\textit{(6.57$\times$)}} & 4.19 & 4.39\\*
  & 4 & \makebox[2.45em][r]{125.8}\,\makebox[4.15em][l]{(+105.9)} & 30.4 & \cellcolor{speedBlue!24}\makebox[2.45em][r]{\textit{4.14$\times$}}\,\makebox[3.55em][l]{\textit{(7.63$\times$)}} & 4.19 & 4.39\\*
  & 16 & \makebox[2.45em][r]{177.4}\,\makebox[4.15em][l]{(+246.0)} & 34.5 & \cellcolor{speedBlue!32}\makebox[2.45em][r]{\textit{5.15$\times$}}\,\makebox[3.55em][l]{\textit{(12.28$\times$)}} & 4.19 & 4.39\\
  \midrule
  \multicolumn{7}{@{}c}{\textbf{Llama3-8B-1048K, Cache Size = 10\%}}\\*
  \midrule
  \multirow{3}{*}{NIAH / 30K} & 1 & \makebox[2.45em][r]{122.3}\,\makebox[4.15em][l]{(+71.4)} & 16.7 & \cellcolor{speedBlue!43}\makebox[2.45em][r]{\textit{7.31$\times$}}\,\makebox[3.55em][l]{\textit{(11.60$\times$)}} & 3.82 & 3.99\\*
  & 4 & \makebox[2.45em][r]{123.1}\,\makebox[4.15em][l]{(+69.9)} & 17.8 & \cellcolor{speedBlue!42}\makebox[2.45em][r]{\textit{6.93$\times$}}\,\makebox[3.55em][l]{\textit{(10.87$\times$)}} & 3.82 & 3.99\\*
  & 16 & \makebox[2.45em][r]{126.1}\,\makebox[4.15em][l]{(+101.5)} & 17.8 & \cellcolor{speedBlue!42}\makebox[2.45em][r]{\textit{7.10$\times$}}\,\makebox[3.55em][l]{\textit{(12.82$\times$)}} & 3.82 & 3.99\\
  \arrayrulecolor{black!25}\specialrule{0.3pt}{1pt}{1pt}\arrayrulecolor{black}
  \multirow{3}{*}{NIAH / 120K} & 1 & \makebox[2.45em][r]{121.4}\,\makebox[4.15em][l]{(+70.2)} & 24.2 & \cellcolor{speedBlue!30}\makebox[2.45em][r]{\textit{5.01$\times$}}\,\makebox[3.55em][l]{\textit{(7.91$\times$)}} & 3.37 & 3.41\\*
  & 4 & \makebox[2.45em][r]{124.7}\,\makebox[4.15em][l]{(+100.0)} & 24.9 & \cellcolor{speedBlue!30}\makebox[2.45em][r]{\textit{5.00$\times$}}\,\makebox[3.55em][l]{\textit{(9.01$\times$)}} & 3.37 & 3.41\\*
  & 16 & \makebox[2.45em][r]{178.4}\,\makebox[4.15em][l]{(+234.1)} & 26.6 & \cellcolor{speedBlue!41}\makebox[2.45em][r]{\textit{6.70$\times$}}\,\makebox[3.55em][l]{\textit{(15.50$\times$)}} & 3.37 & 3.41\\
  \arrayrulecolor{black!25}\specialrule{0.3pt}{1pt}{1pt}\arrayrulecolor{black}
  \multirow{3}{*}{NIAH / 1M} & 1 & \makebox[2.45em][r]{154.1}\,\makebox[4.15em][l]{(+274.3)} & 81.9 & \cellcolor{speedBlue!7}\makebox[2.45em][r]{\textit{1.88$\times$}}\,\makebox[3.55em][l]{\textit{(5.23$\times$)}} & 4.50 & 4.58\\*
  & 4 & \makebox[2.45em][r]{265.6}\,\makebox[4.15em][l]{(+506.7)} & 86.0 & \cellcolor{speedBlue!16}\makebox[2.45em][r]{\textit{3.09$\times$}}\,\makebox[3.55em][l]{\textit{(8.98$\times$)}} & 4.50 & 4.58\\*
  & 16 & \makebox[2.45em][r]{732.3}\,\makebox[4.15em][l]{(+1434.0)} & 145.4 & \cellcolor{speedBlue!31}\makebox[2.45em][r]{\textit{5.04$\times$}}\,\makebox[3.55em][l]{\textit{(14.90$\times$)}} & 4.50 & 4.57\\
  \arrayrulecolor{black!25}\specialrule{0.3pt}{1pt}{1pt}\arrayrulecolor{black}
  \multirow{3}{*}{fwe / 120K} & 1 & \makebox[2.45em][r]{122.8}\,\makebox[4.15em][l]{(+71.2)} & 25.3 & \cellcolor{speedBlue!29}\makebox[2.45em][r]{\textit{4.86$\times$}}\,\makebox[3.55em][l]{\textit{(7.68$\times$)}} & 5.10 & 5.22\\*
  & 4 & \makebox[2.45em][r]{124.0}\,\makebox[4.15em][l]{(+107.3)} & 26.3 & \cellcolor{speedBlue!28}\makebox[2.45em][r]{\textit{4.72$\times$}}\,\makebox[3.55em][l]{\textit{(8.80$\times$)}} & 5.10 & 5.22\\*
  & 16 & \makebox[2.45em][r]{177.5}\,\makebox[4.15em][l]{(+239.1)} & 31.1 & \cellcolor{speedBlue!36}\makebox[2.45em][r]{\textit{5.72$\times$}}\,\makebox[3.55em][l]{\textit{(13.41$\times$)}} & 5.10 & 5.22\\
  \arrayrulecolor{black!25}\specialrule{0.3pt}{1pt}{1pt}\arrayrulecolor{black}
  \multirow{3}{*}{vt / 120K} & 1 & \makebox[2.45em][r]{122.8}\,\makebox[4.15em][l]{(+71.5)} & 28.3 & \cellcolor{speedBlue!25}\makebox[2.45em][r]{\textit{4.33$\times$}}\,\makebox[3.55em][l]{\textit{(6.86$\times$)}} & 7.26 & 7.63\\*
  & 4 & \makebox[2.45em][r]{124.3}\,\makebox[4.15em][l]{(+111.8)} & 29.4 & \cellcolor{speedBlue!25}\makebox[2.45em][r]{\textit{4.24$\times$}}\,\makebox[3.55em][l]{\textit{(8.04$\times$)}} & 7.26 & 7.63\\*
  & 16 & \makebox[2.45em][r]{179.7}\,\makebox[4.15em][l]{(+253.0)} & 32.4 & \cellcolor{speedBlue!35}\makebox[2.45em][r]{\textit{5.54$\times$}}\,\makebox[3.55em][l]{\textit{(13.34$\times$)}} & 7.26 & 7.63\\
  \arrayrulecolor{black!25}\specialrule{0.3pt}{1pt}{1pt}\arrayrulecolor{black}
  \multirow{3}{*}{qa1 / 120K} & 1 & \makebox[2.45em][r]{121.8}\,\makebox[4.15em][l]{(+70.4)} & 24.2 & \cellcolor{speedBlue!31}\makebox[2.45em][r]{\textit{5.03$\times$}}\,\makebox[3.55em][l]{\textit{(7.93$\times$)}} & 3.12 & 3.16\\*
  & 4 & \makebox[2.45em][r]{125.2}\,\makebox[4.15em][l]{(+103.5)} & 24.6 & \cellcolor{speedBlue!31}\makebox[2.45em][r]{\textit{5.09$\times$}}\,\makebox[3.55em][l]{\textit{(9.30$\times$)}} & 3.12 & 3.16\\*
  & 16 & \makebox[2.45em][r]{176.1}\,\makebox[4.15em][l]{(+233.8)} & 26.3 & \cellcolor{speedBlue!41}\makebox[2.45em][r]{\textit{6.70$\times$}}\,\makebox[3.55em][l]{\textit{(15.60$\times$)}} & 3.12 & 3.16\\
  \pagebreak
  \multicolumn{7}{@{}c}{\textbf{Llama3-8B-1048K, Cache Size = 20\%}}\\*
  \midrule
  \multirow{3}{*}{NIAH / 30K} & 1 & \makebox[2.45em][r]{122.4}\,\makebox[4.15em][l]{(+71.5)} & 16.7 & \cellcolor{speedBlue!43}\makebox[2.45em][r]{\textit{7.32$\times$}}\,\makebox[3.55em][l]{\textit{(11.61$\times$)}} & 3.36 & 3.38\\*
  & 4 & \makebox[2.45em][r]{123.3}\,\makebox[4.15em][l]{(+70.0)} & 17.1 & \cellcolor{speedBlue!43}\makebox[2.45em][r]{\textit{7.23$\times$}}\,\makebox[3.55em][l]{\textit{(11.33$\times$)}} & 3.36 & 3.38\\*
  & 16 & \makebox[2.45em][r]{125.4}\,\makebox[4.15em][l]{(+99.2)} & 17.4 & \cellcolor{speedBlue!43}\makebox[2.45em][r]{\textit{7.20$\times$}}\,\makebox[3.55em][l]{\textit{(12.90$\times$)}} & 3.36 & 3.38\\
  \arrayrulecolor{black!25}\specialrule{0.3pt}{1pt}{1pt}\arrayrulecolor{black}
  \multirow{3}{*}{NIAH / 120K} & 1 & \makebox[2.45em][r]{123.4}\,\makebox[4.15em][l]{(+70.6)} & 24.2 & \cellcolor{speedBlue!31}\makebox[2.45em][r]{\textit{5.09$\times$}}\,\makebox[3.55em][l]{\textit{(8.00$\times$)}} & 2.93 & 2.94\\*
  & 4 & \makebox[2.45em][r]{125.8}\,\makebox[4.15em][l]{(+100.6)} & 24.6 & \cellcolor{speedBlue!31}\makebox[2.45em][r]{\textit{5.12$\times$}}\,\makebox[3.55em][l]{\textit{(9.21$\times$)}} & 2.93 & 2.94\\*
  & 16 & \makebox[2.45em][r]{174.7}\,\makebox[4.15em][l]{(+233.8)} & 26.3 & \cellcolor{speedBlue!41}\makebox[2.45em][r]{\textit{6.65$\times$}}\,\makebox[3.55em][l]{\textit{(15.54$\times$)}} & 2.93 & 2.94\\
  \arrayrulecolor{black!25}\specialrule{0.3pt}{1pt}{1pt}\arrayrulecolor{black}
  \multirow{3}{*}{NIAH / 1M} & 1 & \makebox[2.45em][r]{154.1}\,\makebox[4.15em][l]{(+251.5)} & 79.9 & \cellcolor{speedBlue!7}\makebox[2.45em][r]{\textit{1.93$\times$}}\,\makebox[3.55em][l]{\textit{(5.08$\times$)}} & 3.81 & 3.82\\*
  & 4 & \makebox[2.45em][r]{263.1}\,\makebox[4.15em][l]{(+475.1)} & 82.9 & \cellcolor{speedBlue!17}\makebox[2.45em][r]{\textit{3.17$\times$}}\,\makebox[3.55em][l]{\textit{(8.90$\times$)}} & 3.81 & 3.82\\*
  & 16 & \makebox[2.45em][r]{759.5}\,\makebox[4.15em][l]{(+1373.9)} & 136.2 & \cellcolor{speedBlue!35}\makebox[2.45em][r]{\textit{5.58$\times$}}\,\makebox[3.55em][l]{\textit{(15.66$\times$)}} & 3.81 & 3.82\\
  \arrayrulecolor{black!25}\specialrule{0.3pt}{1pt}{1pt}\arrayrulecolor{black}
  \multirow{3}{*}{fwe / 120K} & 1 & \makebox[2.45em][r]{122.5}\,\makebox[4.15em][l]{(+70.8)} & 24.6 & \cellcolor{speedBlue!30}\makebox[2.45em][r]{\textit{4.98$\times$}}\,\makebox[3.55em][l]{\textit{(7.86$\times$)}} & 4.52 & 4.50\\*
  & 4 & \makebox[2.45em][r]{124.1}\,\makebox[4.15em][l]{(+103.7)} & 25.3 & \cellcolor{speedBlue!30}\makebox[2.45em][r]{\textit{4.91$\times$}}\,\makebox[3.55em][l]{\textit{(9.02$\times$)}} & 4.52 & 4.50\\*
  & 16 & \makebox[2.45em][r]{177.7}\,\makebox[4.15em][l]{(+233.9)} & 26.6 & \cellcolor{speedBlue!41}\makebox[2.45em][r]{\textit{6.67$\times$}}\,\makebox[3.55em][l]{\textit{(15.46$\times$)}} & 4.52 & 4.50\\
  \arrayrulecolor{black!25}\specialrule{0.3pt}{1pt}{1pt}\arrayrulecolor{black}
  \multirow{3}{*}{vt / 120K} & 1 & \makebox[2.45em][r]{122.2}\,\makebox[4.15em][l]{(+70.5)} & 25.3 & \cellcolor{speedBlue!29}\makebox[2.45em][r]{\textit{4.84$\times$}}\,\makebox[3.55em][l]{\textit{(7.63$\times$)}} & 5.63 & 5.65\\*
  & 4 & \makebox[2.45em][r]{124.4}\,\makebox[4.15em][l]{(+104.5)} & 26.3 & \cellcolor{speedBlue!28}\makebox[2.45em][r]{\textit{4.74$\times$}}\,\makebox[3.55em][l]{\textit{(8.71$\times$)}} & 5.63 & 5.65\\*
  & 16 & \makebox[2.45em][r]{177.7}\,\makebox[4.15em][l]{(+238.2)} & 27.3 & \cellcolor{speedBlue!40}\makebox[2.45em][r]{\textit{6.51$\times$}}\,\makebox[3.55em][l]{\textit{(15.23$\times$)}} & 5.63 & 5.65\\
  \arrayrulecolor{black!25}\specialrule{0.3pt}{1pt}{1pt}\arrayrulecolor{black}
  \multirow{3}{*}{qa1 / 120K} & 1 & \makebox[2.45em][r]{121.4}\,\makebox[4.15em][l]{(+70.2)} & 24.2 & \cellcolor{speedBlue!30}\makebox[2.45em][r]{\textit{5.01$\times$}}\,\makebox[3.55em][l]{\textit{(7.91$\times$)}} & 2.79 & 2.79\\*
  & 4 & \makebox[2.45em][r]{123.9}\,\makebox[4.15em][l]{(+102.2)} & 24.2 & \cellcolor{speedBlue!31}\makebox[2.45em][r]{\textit{5.11$\times$}}\,\makebox[3.55em][l]{\textit{(9.33$\times$)}} & 2.79 & 2.78\\*
  & 16 & \makebox[2.45em][r]{177.0}\,\makebox[4.15em][l]{(+231.6)} & 26.3 & \cellcolor{speedBlue!41}\makebox[2.45em][r]{\textit{6.74$\times$}}\,\makebox[3.55em][l]{\textit{(15.55$\times$)}} & 2.79 & 2.78\\
  \midrule
  \multicolumn{7}{@{}c}{\textbf{Qwen2.5-7B, Cache Size = 5\%}}\\*
  \midrule
  \multirow{3}{*}{NIAH / 30K} & 1 & \makebox[2.45em][r]{121.4}\,\makebox[4.15em][l]{(+73.0)} & 21.5 & \cellcolor{speedBlue!35}\makebox[2.45em][r]{\textit{5.65$\times$}}\,\makebox[3.55em][l]{\textit{(9.04$\times$)}} & 12.24 & 13.38\\*
  & 4 & \makebox[2.45em][r]{123.2}\,\makebox[4.15em][l]{(+69.4)} & 22.5 & \cellcolor{speedBlue!34}\makebox[2.45em][r]{\textit{5.47$\times$}}\,\makebox[3.55em][l]{\textit{(8.55$\times$)}} & 12.24 & 13.38\\*
  & 16 & \makebox[2.45em][r]{124.0}\,\makebox[4.15em][l]{(+82.2)} & 23.6 & \cellcolor{speedBlue!32}\makebox[2.45em][r]{\textit{5.26$\times$}}\,\makebox[3.55em][l]{\textit{(8.76$\times$)}} & 12.24 & 13.39\\
  \arrayrulecolor{black!25}\specialrule{0.3pt}{1pt}{1pt}\arrayrulecolor{black}
  \multirow{3}{*}{NIAH / 120K} & 1 & \makebox[2.45em][r]{121.0}\,\makebox[4.15em][l]{(+70.0)} & 36.9 & \cellcolor{speedBlue!17}\makebox[2.45em][r]{\textit{3.28$\times$}}\,\makebox[3.55em][l]{\textit{(5.18$\times$)}} & 15.75 & 16.44\\*
  & 4 & \makebox[2.45em][r]{124.4}\,\makebox[4.15em][l]{(+90.9)} & 38.9 & \cellcolor{speedBlue!17}\makebox[2.45em][r]{\textit{3.20$\times$}}\,\makebox[3.55em][l]{\textit{(5.53$\times$)}} & 15.75 & 16.43\\*
  & 16 & \makebox[2.45em][r]{136.6}\,\makebox[4.15em][l]{(+210.6)} & 41.0 & \cellcolor{speedBlue!18}\makebox[2.45em][r]{\textit{3.34$\times$}}\,\makebox[3.55em][l]{\textit{(8.48$\times$)}} & 15.75 & 16.43\\
  \arrayrulecolor{black!25}\specialrule{0.3pt}{1pt}{1pt}\arrayrulecolor{black}
  \multirow{3}{*}{fwe / 120K} & 1 & \makebox[2.45em][r]{123.6}\,\makebox[4.15em][l]{(+71.0)} & 35.8 & \cellcolor{speedBlue!19}\makebox[2.45em][r]{\textit{3.45$\times$}}\,\makebox[3.55em][l]{\textit{(5.43$\times$)}} & 15.77 & 16.48\\*
  & 4 & \makebox[2.45em][r]{123.1}\,\makebox[4.15em][l]{(+89.9)} & 38.9 & \cellcolor{speedBlue!16}\makebox[2.45em][r]{\textit{3.16$\times$}}\,\makebox[3.55em][l]{\textit{(5.47$\times$)}} & 15.77 & 16.48\\*
  & 16 & \makebox[2.45em][r]{139.9}\,\makebox[4.15em][l]{(+203.5)} & 39.9 & \cellcolor{speedBlue!19}\makebox[2.45em][r]{\textit{3.50$\times$}}\,\makebox[3.55em][l]{\textit{(8.60$\times$)}} & 15.77 & 16.49\\
  \arrayrulecolor{black!25}\specialrule{0.3pt}{1pt}{1pt}\arrayrulecolor{black}
  \multirow{3}{*}{vt / 120K} & 1 & \makebox[2.45em][r]{120.7}\,\makebox[4.15em][l]{(+70.0)} & 35.8 & \cellcolor{speedBlue!18}\makebox[2.45em][r]{\textit{3.37$\times$}}\,\makebox[3.55em][l]{\textit{(5.32$\times$)}} & 14.02 & 14.76\\*
  & 4 & \makebox[2.45em][r]{122.9}\,\makebox[4.15em][l]{(+89.7)} & 37.9 & \cellcolor{speedBlue!17}\makebox[2.45em][r]{\textit{3.24$\times$}}\,\makebox[3.55em][l]{\textit{(5.61$\times$)}} & 14.02 & 14.76\\*
  & 16 & \makebox[2.45em][r]{138.3}\,\makebox[4.15em][l]{(+199.6)} & 39.9 & \cellcolor{speedBlue!19}\makebox[2.45em][r]{\textit{3.46$\times$}}\,\makebox[3.55em][l]{\textit{(8.46$\times$)}} & 14.02 & 14.76\\
  \arrayrulecolor{black!25}\specialrule{0.3pt}{1pt}{1pt}\arrayrulecolor{black}
  \multirow{3}{*}{qa1 / 120K} & 1 & \makebox[2.45em][r]{121.4}\,\makebox[4.15em][l]{(+69.7)} & 35.8 & \cellcolor{speedBlue!18}\makebox[2.45em][r]{\textit{3.39$\times$}}\,\makebox[3.55em][l]{\textit{(5.33$\times$)}} & 13.71 & 14.24\\*
  & 4 & \makebox[2.45em][r]{124.9}\,\makebox[4.15em][l]{(+91.7)} & 37.9 & \cellcolor{speedBlue!17}\makebox[2.45em][r]{\textit{3.30$\times$}}\,\makebox[3.55em][l]{\textit{(5.71$\times$)}} & 13.71 & 14.23\\*
  & 16 & \makebox[2.45em][r]{144.4}\,\makebox[4.15em][l]{(+201.9)} & 38.9 & \cellcolor{speedBlue!21}\makebox[2.45em][r]{\textit{3.71$\times$}}\,\makebox[3.55em][l]{\textit{(8.90$\times$)}} & 13.71 & 14.24\\
  \midrule
  \multicolumn{7}{@{}c}{\textbf{Qwen2.5-7B, Cache Size = 10\%}}\\*
  \midrule
  \multirow{3}{*}{NIAH / 30K} & 1 & \makebox[2.45em][r]{121.6}\,\makebox[4.15em][l]{(+74.0)} & 18.4 & \cellcolor{speedBlue!40}\makebox[2.45em][r]{\textit{6.60$\times$}}\,\makebox[3.55em][l]{\textit{(10.63$\times$)}} & 7.33 & 7.84\\*
  & 4 & \makebox[2.45em][r]{122.4}\,\makebox[4.15em][l]{(+69.4)} & 19.5 & \cellcolor{speedBlue!39}\makebox[2.45em][r]{\textit{6.29$\times$}}\,\makebox[3.55em][l]{\textit{(9.86$\times$)}} & 7.33 & 7.84\\*
  & 16 & \makebox[2.45em][r]{125.1}\,\makebox[4.15em][l]{(+76.1)} & 19.5 & \cellcolor{speedBlue!40}\makebox[2.45em][r]{\textit{6.43$\times$}}\,\makebox[3.55em][l]{\textit{(10.34$\times$)}} & 7.33 & 7.84\\
  \arrayrulecolor{black!25}\specialrule{0.3pt}{1pt}{1pt}\arrayrulecolor{black}
  \multirow{3}{*}{NIAH / 120K} & 1 & \makebox[2.45em][r]{121.6}\,\makebox[4.15em][l]{(+70.0)} & 28.7 & \cellcolor{speedBlue!25}\makebox[2.45em][r]{\textit{4.24$\times$}}\,\makebox[3.55em][l]{\textit{(6.68$\times$)}} & 9.40 & 9.67\\*
  & 4 & \makebox[2.45em][r]{123.8}\,\makebox[4.15em][l]{(+83.4)} & 29.7 & \cellcolor{speedBlue!24}\makebox[2.45em][r]{\textit{4.17$\times$}}\,\makebox[3.55em][l]{\textit{(6.98$\times$)}} & 9.40 & 9.67\\*
  & 16 & \makebox[2.45em][r]{143.6}\,\makebox[4.15em][l]{(+186.7)} & 30.7 & \cellcolor{speedBlue!28}\makebox[2.45em][r]{\textit{4.67$\times$}}\,\makebox[3.55em][l]{\textit{(10.75$\times$)}} & 9.40 & 9.67\\
  \arrayrulecolor{black!25}\specialrule{0.3pt}{1pt}{1pt}\arrayrulecolor{black}
  \multirow{3}{*}{fwe / 120K} & 1 & \makebox[2.45em][r]{121.2}\,\makebox[4.15em][l]{(+70.0)} & 27.6 & \cellcolor{speedBlue!26}\makebox[2.45em][r]{\textit{4.38$\times$}}\,\makebox[3.55em][l]{\textit{(6.92$\times$)}} & 9.28 & 9.60\\*
  & 4 & \makebox[2.45em][r]{124.3}\,\makebox[4.15em][l]{(+79.7)} & 29.7 & \cellcolor{speedBlue!24}\makebox[2.45em][r]{\textit{4.18$\times$}}\,\makebox[3.55em][l]{\textit{(6.87$\times$)}} & 9.28 & 9.60\\*
  & 16 & \makebox[2.45em][r]{140.8}\,\makebox[4.15em][l]{(+181.7)} & 30.7 & \cellcolor{speedBlue!27}\makebox[2.45em][r]{\textit{4.58$\times$}}\,\makebox[3.55em][l]{\textit{(10.50$\times$)}} & 9.28 & 9.60\\
  \arrayrulecolor{black!25}\specialrule{0.3pt}{1pt}{1pt}\arrayrulecolor{black}
  \multirow{3}{*}{vt / 120K} & 1 & \makebox[2.45em][r]{120.5}\,\makebox[4.15em][l]{(+70.0)} & 27.6 & \cellcolor{speedBlue!26}\makebox[2.45em][r]{\textit{4.36$\times$}}\,\makebox[3.55em][l]{\textit{(6.89$\times$)}} & 7.31 & 7.67\\*
  & 4 & \makebox[2.45em][r]{123.4}\,\makebox[4.15em][l]{(+78.1)} & 28.7 & \cellcolor{speedBlue!25}\makebox[2.45em][r]{\textit{4.31$\times$}}\,\makebox[3.55em][l]{\textit{(7.03$\times$)}} & 7.31 & 7.67\\*
  & 16 & \makebox[2.45em][r]{134.8}\,\makebox[4.15em][l]{(+176.2)} & 29.7 & \cellcolor{speedBlue!27}\makebox[2.45em][r]{\textit{4.54$\times$}}\,\makebox[3.55em][l]{\textit{(10.47$\times$)}} & 7.31 & 7.67\\
  \arrayrulecolor{black!25}\specialrule{0.3pt}{1pt}{1pt}\arrayrulecolor{black}
  \multirow{3}{*}{qa1 / 120K} & 1 & \makebox[2.45em][r]{121.4}\,\makebox[4.15em][l]{(+69.8)} & 27.6 & \cellcolor{speedBlue!26}\makebox[2.45em][r]{\textit{4.39$\times$}}\,\makebox[3.55em][l]{\textit{(6.91$\times$)}} & 7.75 & 7.99\\*
  & 4 & \makebox[2.45em][r]{124.3}\,\makebox[4.15em][l]{(+79.9)} & 28.7 & \cellcolor{speedBlue!25}\makebox[2.45em][r]{\textit{4.33$\times$}}\,\makebox[3.55em][l]{\textit{(7.12$\times$)}} & 7.75 & 7.99\\*
  & 16 & \makebox[2.45em][r]{142.6}\,\makebox[4.15em][l]{(+179.4)} & 29.7 & \cellcolor{speedBlue!29}\makebox[2.45em][r]{\textit{4.80$\times$}}\,\makebox[3.55em][l]{\textit{(10.84$\times$)}} & 7.75 & 7.98\\
  \pagebreak
  \multicolumn{7}{@{}c}{\textbf{Qwen2.5-7B, Cache Size = 20\%}}\\*
  \midrule
  \multirow{3}{*}{NIAH / 30K} & 1 & \makebox[2.45em][r]{121.2}\,\makebox[4.15em][l]{(+73.9)} & 18.4 & \cellcolor{speedBlue!40}\makebox[2.45em][r]{\textit{6.58$\times$}}\,\makebox[3.55em][l]{\textit{(10.60$\times$)}} & 5.61 & 5.73\\*
  & 4 & \makebox[2.45em][r]{122.7}\,\makebox[4.15em][l]{(+69.6)} & 18.4 & \cellcolor{speedBlue!41}\makebox[2.45em][r]{\textit{6.66$\times$}}\,\makebox[3.55em][l]{\textit{(10.44$\times$)}} & 5.61 & 5.73\\*
  & 16 & \makebox[2.45em][r]{123.8}\,\makebox[4.15em][l]{(+72.9)} & 18.4 & \cellcolor{speedBlue!41}\makebox[2.45em][r]{\textit{6.72$\times$}}\,\makebox[3.55em][l]{\textit{(10.68$\times$)}} & 5.61 & 5.72\\
  \arrayrulecolor{black!25}\specialrule{0.3pt}{1pt}{1pt}\arrayrulecolor{black}
  \multirow{3}{*}{NIAH / 120K} & 1 & \makebox[2.45em][r]{122.6}\,\makebox[4.15em][l]{(+70.9)} & 26.6 & \cellcolor{speedBlue!27}\makebox[2.45em][r]{\textit{4.61$\times$}}\,\makebox[3.55em][l]{\textit{(7.27$\times$)}} & 6.79 & 6.89\\*
  & 4 & \makebox[2.45em][r]{123.1}\,\makebox[4.15em][l]{(+75.8)} & 27.6 & \cellcolor{speedBlue!26}\makebox[2.45em][r]{\textit{4.45$\times$}}\,\makebox[3.55em][l]{\textit{(7.20$\times$)}} & 6.79 & 6.90\\*
  & 16 & \makebox[2.45em][r]{144.0}\,\makebox[4.15em][l]{(+175.1)} & 27.6 & \cellcolor{speedBlue!32}\makebox[2.45em][r]{\textit{5.21$\times$}}\,\makebox[3.55em][l]{\textit{(11.54$\times$)}} & 6.79 & 6.90\\
  \arrayrulecolor{black!25}\specialrule{0.3pt}{1pt}{1pt}\arrayrulecolor{black}
  \multirow{3}{*}{fwe / 120K} & 1 & \makebox[2.45em][r]{122.0}\,\makebox[4.15em][l]{(+70.3)} & 25.6 & \cellcolor{speedBlue!29}\makebox[2.45em][r]{\textit{4.77$\times$}}\,\makebox[3.55em][l]{\textit{(7.51$\times$)}} & 6.84 & 6.92\\*
  & 4 & \makebox[2.45em][r]{129.0}\,\makebox[4.15em][l]{(+76.6)} & 26.6 & \cellcolor{speedBlue!29}\makebox[2.45em][r]{\textit{4.85$\times$}}\,\makebox[3.55em][l]{\textit{(7.73$\times$)}} & 6.84 & 6.92\\*
  & 16 & \makebox[2.45em][r]{134.0}\,\makebox[4.15em][l]{(+171.3)} & 27.6 & \cellcolor{speedBlue!29}\makebox[2.45em][r]{\textit{4.85$\times$}}\,\makebox[3.55em][l]{\textit{(11.04$\times$)}} & 6.84 & 6.92\\
  \arrayrulecolor{black!25}\specialrule{0.3pt}{1pt}{1pt}\arrayrulecolor{black}
  \multirow{3}{*}{vt / 120K} & 1 & \makebox[2.45em][r]{121.4}\,\makebox[4.15em][l]{(+70.7)} & 25.6 & \cellcolor{speedBlue!28}\makebox[2.45em][r]{\textit{4.74$\times$}}\,\makebox[3.55em][l]{\textit{(7.51$\times$)}} & 5.25 & 5.33\\*
  & 4 & \makebox[2.45em][r]{122.7}\,\makebox[4.15em][l]{(+74.0)} & 26.6 & \cellcolor{speedBlue!27}\makebox[2.45em][r]{\textit{4.61$\times$}}\,\makebox[3.55em][l]{\textit{(7.39$\times$)}} & 5.25 & 5.33\\*
  & 16 & \makebox[2.45em][r]{133.7}\,\makebox[4.15em][l]{(+168.2)} & 26.6 & \cellcolor{speedBlue!31}\makebox[2.45em][r]{\textit{5.02$\times$}}\,\makebox[3.55em][l]{\textit{(11.34$\times$)}} & 5.25 & 5.33\\
  \arrayrulecolor{black!25}\specialrule{0.3pt}{1pt}{1pt}\arrayrulecolor{black}
  \multirow{3}{*}{qa1 / 120K} & 1 & \makebox[2.45em][r]{121.5}\,\makebox[4.15em][l]{(+70.4)} & 25.6 & \cellcolor{speedBlue!28}\makebox[2.45em][r]{\textit{4.75$\times$}}\,\makebox[3.55em][l]{\textit{(7.49$\times$)}} & 5.41 & 5.49\\*
  & 4 & \makebox[2.45em][r]{126.4}\,\makebox[4.15em][l]{(+76.0)} & 26.6 & \cellcolor{speedBlue!28}\makebox[2.45em][r]{\textit{4.75$\times$}}\,\makebox[3.55em][l]{\textit{(7.60$\times$)}} & 5.41 & 5.49\\*
  & 16 & \makebox[2.45em][r]{141.4}\,\makebox[4.15em][l]{(+170.2)} & 27.6 & \cellcolor{speedBlue!31}\makebox[2.45em][r]{\textit{5.12$\times$}}\,\makebox[3.55em][l]{\textit{(11.27$\times$)}} & 5.41 & 5.49\\
\end{longtable}
}

\section{Extended Fused Sparse Attention Results}
\label{app:fused}

Table~\ref{tab:app-fused} extends the evaluation of the fused sparse attention kernel (\S\ref{subsec:eval-fused}) to Llama3.1-8B and Qwen2.5-7B. Both models exhibit scaling trends consistent with Llama3-8B-1048K in Table~\ref{tab:fused}: V2 outperforms V1 by $1.1\text{--}2.7\times$ on Llama3.1-8B ($1.3\text{--}2.5\times$ in the typical $5\text{--}20\%$ miss ratio range) and $1.2\text{--}2.7\times$ on Qwen2.5-7B ($1.4\text{--}2.7\times$ in the same range), demonstrating that our fused sparse attention kernel generalizes well across model architectures.

{\footnotesize
\setlength{\tabcolsep}{6.5pt}
\setlength{\LTcapwidth}{\textwidth}
\renewcommand{\arraystretch}{1.02}
\begin{longtable}{@{}l cccccc}
  \caption{Single-layer attention latency ($\mu$s) on Llama3.1-8B and Qwen2.5-7B (NIAH) across different cache miss ratios. Both V1 and V2 outperform Full FlashAttention by reading far fewer KV tokens, while V2 eliminates intermediate HBM staging and consistently outperforms V1.}
  \label{tab:app-fused}\\
  \toprule
  & \multicolumn{6}{c}{Cache Miss Ratio}\\
  \cmidrule(l){2-7}
  Method & 0\% & 5\% & 10\% & 20\% & 50\% & 100\%\\
  \midrule
  \endfirsthead
  \caption[]{Single-layer attention latency ($\mu$s) across different cache miss ratios (continued).}\\
  \toprule
  & \multicolumn{6}{c}{Cache Miss Ratio}\\
  \cmidrule(l){2-7}
  Method & 0\% & 5\% & 10\% & 20\% & 50\% & 100\%\\
  \midrule
  \endhead
  \midrule
  \multicolumn{7}{r}{\textit{Continued on next page}}\\
  \endfoot
  \bottomrule
  \endlastfoot
  \multicolumn{7}{@{}c}{\textbf{Llama3.1-8B}}\\*
  \midrule
  \multicolumn{7}{@{}l}{\textbf{\textit{B1/30K \hspace{0.5em}Full FlashAttention: 98.3\,$\boldsymbol{\mu}$s}}}\\*
  V1 & 33.8 & 46.1 & 51.2 & 61.4 & 95.2 & 148.5\\*
  V2 & 17.4 & 22.5 & 25.6 & 34.8 & 57.3 & 92.2\\*
  \textit{Speedup (vs.\ V1)} & \cellcolor{speedBlue!18}\textit{1.94$\times$} & \cellcolor{speedBlue!20}\textit{2.05$\times$} & \cellcolor{speedBlue!19}\textit{2.00$\times$} & \cellcolor{speedBlue!15}\textit{1.76$\times$} & \cellcolor{speedBlue!13}\textit{1.66$\times$} & \cellcolor{speedBlue!12}\textit{1.61$\times$}\\
  \arrayrulecolor{black!35}\specialrule{0.35pt}{1.5pt}{1.5pt}\arrayrulecolor{black}
  \multicolumn{7}{@{}l}{\textbf{\textit{B4/30K \hspace{0.5em}Full FlashAttention: 310.3\,$\boldsymbol{\mu}$s}}}\\*
  V1 & 57.3 & 72.7 & 82.9 & 121.9 & 225.3 & 393.2\\*
  V2 & 28.7 & 37.9 & 47.1 & 81.9 & 174.1 & 312.3\\*
  \textit{Speedup (vs.\ V1)} & \cellcolor{speedBlue!19}\textit{2.00$\times$} & \cellcolor{speedBlue!17}\textit{1.92$\times$} & \cellcolor{speedBlue!14}\textit{1.76$\times$} & \cellcolor{speedBlue!9}\textit{1.49$\times$} & \cellcolor{speedBlue!6}\textit{1.29$\times$} & \cellcolor{speedBlue!5}\textit{1.26$\times$}\\
  \arrayrulecolor{black!35}\specialrule{0.35pt}{1.5pt}{1.5pt}\arrayrulecolor{black}
  \multicolumn{7}{@{}l}{\textbf{\textit{B16/30K \hspace{0.5em}Full FlashAttention: 1169.4\,$\boldsymbol{\mu}$s}}}\\*
  V1 & 158.7 & 190.5 & 228.3 & 375.8 & 752.6 & 1391.6\\*
  V2 & 71.7 & 96.3 & 133.1 & 281.6 & 662.5 & 1196.0\\*
  \textit{Speedup (vs.\ V1)} & \cellcolor{speedBlue!23}\textit{2.21$\times$} & \cellcolor{speedBlue!19}\textit{1.98$\times$} & \cellcolor{speedBlue!14}\textit{1.72$\times$} & \cellcolor{speedBlue!6}\textit{1.33$\times$} & \cellcolor{speedBlue!3}\textit{1.14$\times$} & \cellcolor{speedBlue!3}\textit{1.16$\times$}\\
  \arrayrulecolor{black!35}\specialrule{0.35pt}{1.5pt}{1.5pt}\arrayrulecolor{black}
  \multicolumn{7}{@{}l}{\textbf{\textit{B1/120K \hspace{0.5em}Full FlashAttention: 315.4\,$\boldsymbol{\mu}$s}}}\\*
  V1 & 78.8 & 98.3 & 113.7 & 157.7 & 281.6 & 507.9\\*
  V2 & 29.7 & 38.9 & 52.2 & 82.9 & 171.0 & 314.4\\*
  \textit{Speedup (vs.\ V1)} & \cellcolor{speedBlue!31}\textit{2.65$\times$} & \cellcolor{speedBlue!29}\textit{2.53$\times$} & \cellcolor{speedBlue!22}\textit{2.18$\times$} & \cellcolor{speedBlue!17}\textit{1.90$\times$} & \cellcolor{speedBlue!12}\textit{1.65$\times$} & \cellcolor{speedBlue!12}\textit{1.62$\times$}\\
  \arrayrulecolor{black!35}\specialrule{0.35pt}{1.5pt}{1.5pt}\arrayrulecolor{black}
  \multicolumn{7}{@{}l}{\textbf{\textit{B4/120K \hspace{0.5em}Full FlashAttention: 1171.5\,$\boldsymbol{\mu}$s}}}\\*
  V1 & 149.5 & 192.5 & 257.0 & 413.7 & 860.2 & 1611.8\\*
  V2 & 72.7 & 91.1 & 146.4 & 280.6 & 662.5 & 1197.1\\*
  \textit{Speedup (vs.\ V1)} & \cellcolor{speedBlue!20}\textit{2.06$\times$} & \cellcolor{speedBlue!21}\textit{2.11$\times$} & \cellcolor{speedBlue!14}\textit{1.76$\times$} & \cellcolor{speedBlue!9}\textit{1.47$\times$} & \cellcolor{speedBlue!6}\textit{1.30$\times$} & \cellcolor{speedBlue!7}\textit{1.35$\times$}\\
  \pagebreak
  \multicolumn{7}{@{}l}{\textbf{\textit{B16/120K \hspace{0.5em}Full FlashAttention: 4622.3\,$\boldsymbol{\mu}$s}}}\\*
  V1 & 522.2 & 631.8 & 854.0 & 1391.6 & 2905.1 & 5434.4\\*
  V2 & 217.1 & 297.0 & 532.5 & 1073.2 & 2602.0 & 4714.5\\*
  \textit{Speedup (vs.\ V1)} & \cellcolor{speedBlue!27}\textit{2.41$\times$} & \cellcolor{speedBlue!21}\textit{2.13$\times$} & \cellcolor{speedBlue!11}\textit{1.60$\times$} & \cellcolor{speedBlue!6}\textit{1.30$\times$} & \cellcolor{speedBlue!2}\textit{1.12$\times$} & \cellcolor{speedBlue!3}\textit{1.15$\times$}\\
  \midrule
  \multicolumn{7}{@{}c}{\textbf{Qwen2.5-7B}}\\*
  \midrule
  \multicolumn{7}{@{}l}{\textbf{\textit{B1/30K \hspace{0.5em}Full FlashAttention: 66.6\,$\boldsymbol{\mu}$s}}}\\*
  V1 & 35.8 & 47.1 & 50.2 & 54.3 & 78.8 & 113.7\\*
  V2 & 17.4 & 20.5 & 22.5 & 25.6 & 38.9 & 56.3\\*
  \textit{Speedup (vs.\ V1)} & \cellcolor{speedBlue!20}\textit{2.06$\times$} & \cellcolor{speedBlue!25}\textit{2.30$\times$} & \cellcolor{speedBlue!23}\textit{2.23$\times$} & \cellcolor{speedBlue!21}\textit{2.12$\times$} & \cellcolor{speedBlue!20}\textit{2.03$\times$} & \cellcolor{speedBlue!19}\textit{2.02$\times$}\\
  \arrayrulecolor{black!35}\specialrule{0.35pt}{1.5pt}{1.5pt}\arrayrulecolor{black}
  \multicolumn{7}{@{}l}{\textbf{\textit{B4/30K \hspace{0.5em}Full FlashAttention: 174.1\,$\boldsymbol{\mu}$s}}}\\*
  V1 & 42.0 & 54.3 & 63.5 & 78.8 & 141.3 & 232.4\\*
  V2 & 21.5 & 28.7 & 36.9 & 49.1 & 98.3 & 169.0\\*
  \textit{Speedup (vs.\ V1)} & \cellcolor{speedBlue!18}\textit{1.95$\times$} & \cellcolor{speedBlue!17}\textit{1.89$\times$} & \cellcolor{speedBlue!14}\textit{1.72$\times$} & \cellcolor{speedBlue!11}\textit{1.60$\times$} & \cellcolor{speedBlue!8}\textit{1.44$\times$} & \cellcolor{speedBlue!7}\textit{1.38$\times$}\\
  \arrayrulecolor{black!35}\specialrule{0.35pt}{1.5pt}{1.5pt}\arrayrulecolor{black}
  \multicolumn{7}{@{}l}{\textbf{\textit{B16/30K \hspace{0.5em}Full FlashAttention: 622.6\,$\boldsymbol{\mu}$s}}}\\*
  V1 & 95.2 & 114.7 & 149.5 & 202.8 & 413.7 & 748.5\\*
  V2 & 51.2 & 60.4 & 93.2 & 144.4 & 352.3 & 621.6\\*
  \textit{Speedup (vs.\ V1)} & \cellcolor{speedBlue!16}\textit{1.86$\times$} & \cellcolor{speedBlue!17}\textit{1.90$\times$} & \cellcolor{speedBlue!11}\textit{1.60$\times$} & \cellcolor{speedBlue!8}\textit{1.40$\times$} & \cellcolor{speedBlue!3}\textit{1.17$\times$} & \cellcolor{speedBlue!4}\textit{1.20$\times$}\\
  \arrayrulecolor{black!35}\specialrule{0.35pt}{1.5pt}{1.5pt}\arrayrulecolor{black}
  \multicolumn{7}{@{}l}{\textbf{\textit{B1/120K \hspace{0.5em}Full FlashAttention: 178.2\,$\boldsymbol{\mu}$s}}}\\*
  V1 & 56.3 & 79.9 & 91.1 & 114.7 & 203.8 & 359.4\\*
  V2 & 24.6 & 29.7 & 37.9 & 51.2 & 93.2 & 170.0\\*
  \textit{Speedup (vs.\ V1)} & \cellcolor{speedBlue!25}\textit{2.29$\times$} & \cellcolor{speedBlue!32}\textit{2.69$\times$} & \cellcolor{speedBlue!27}\textit{2.41$\times$} & \cellcolor{speedBlue!24}\textit{2.24$\times$} & \cellcolor{speedBlue!23}\textit{2.19$\times$} & \cellcolor{speedBlue!21}\textit{2.11$\times$}\\
  \arrayrulecolor{black!35}\specialrule{0.35pt}{1.5pt}{1.5pt}\arrayrulecolor{black}
  \multicolumn{7}{@{}l}{\textbf{\textit{B4/120K \hspace{0.5em}Full FlashAttention: 623.6\,$\boldsymbol{\mu}$s}}}\\*
  V1 & 104.5 & 128.0 & 160.8 & 239.6 & 489.5 & 927.7\\*
  V2 & 54.3 & 56.3 & 84.0 & 145.4 & 337.9 & 618.5\\*
  \textit{Speedup (vs.\ V1)} & \cellcolor{speedBlue!18}\textit{1.92$\times$} & \cellcolor{speedBlue!24}\textit{2.27$\times$} & \cellcolor{speedBlue!17}\textit{1.91$\times$} & \cellcolor{speedBlue!12}\textit{1.65$\times$} & \cellcolor{speedBlue!9}\textit{1.45$\times$} & \cellcolor{speedBlue!9}\textit{1.50$\times$}\\
  \arrayrulecolor{black!35}\specialrule{0.35pt}{1.5pt}{1.5pt}\arrayrulecolor{black}
  \multicolumn{7}{@{}l}{\textbf{\textit{B16/120K \hspace{0.5em}Full FlashAttention: 2428.9\,$\boldsymbol{\mu}$s}}}\\*
  V1 & 304.1 & 363.5 & 495.6 & 761.9 & 1582.1 & 2949.1\\*
  V2 & 134.1 & 156.7 & 285.7 & 539.6 & 1326.1 & 2402.3\\*
  \textit{Speedup (vs.\ V1)} & \cellcolor{speedBlue!24}\textit{2.27$\times$} & \cellcolor{speedBlue!25}\textit{2.32$\times$} & \cellcolor{speedBlue!14}\textit{1.73$\times$} & \cellcolor{speedBlue!8}\textit{1.41$\times$} & \cellcolor{speedBlue!4}\textit{1.19$\times$} & \cellcolor{speedBlue!4}\textit{1.23$\times$}\\
\end{longtable}
}

\section{Discussion}
\label{app:discussion}

Distributed parallelism~\citep{shoeybi2019megatron} and prefill--decode (PD) disaggregation~\citep{zhong2024distserve, patel2024splitwise, qin2025mooncake} are widely used in production LLM serving. \method{} integrates naturally with both, as we describe below.

All data structures and kernels in \method{} (including clustering, Meta Index, Cluster Mapping Table, GPU Block Cache, and GPU CLOCK management) operate independently for each $(\text{layer}, \text{kv\_head})$. This allows \method{} to work with standard serving parallelism without requiring cross-GPU synchronization of metadata or cache states. Under \emph{Pipeline Parallelism (PP)} and \emph{Data Parallelism (DP)}, each pipeline stage or replica runs independently, with no extra communication. Under \emph{Tensor Parallelism (TP)}, query and KV heads are distributed across GPUs, and each GPU can independently build its index, manage its cache, and perform attention for its local KV heads, with more available HBM per head for dynamic cache allocation. Under \emph{Context Parallelism (CP)}, since segmented clustering runs independently on $8\text{K}$-token segments, each rank can build and query its local index. Ranks only need to exchange scalar log-sum-exp values and partial outputs to combine the attention results.

In PD-disaggregated serving, since dynamic sparsity may select different clusters at each decoding step, lossless retrieval requires keeping the full KV cache accessible in host DRAM or a shared KV pool~\citep{qin2025mooncake}. Nevertheless, \method{} avoids transferring the entire KV cache into decode GPU memory. Instead, the prefill node performs lightweight segmented clustering and sends only the compact Meta Index and steady zone to decode GPU HBM, while streaming the cluster-organized KV cache to decode host DRAM during prefill. Alternatively, cache misses can be served on demand from an RDMA KV pool. This approach reduces GPU memory usage at the decode node and minimizes GPU transfer volume.

\end{document}